\documentclass[a4paper,10pt,final,5p,times,twocolumn,number]{elsarticle}

\usepackage[T1]{fontenc}
\usepackage[utf8]{inputenc}
\usepackage{amsmath,amssymb,amsthm,mathtools,bm}
\usepackage{graphicx,booktabs,array,multirow,xcolor,float}
\usepackage{microtype}
\usepackage{tikz}
\usetikzlibrary{arrows.meta,positioning,calc}
\usepackage{algorithm,algpseudocode,capt-of,eurosym,url,etoolbox,xspace}
\biboptions{sort&compress}
\usepackage{mdframed}
\usepackage{etoolbox}

\mdfdefinestyle{reviewbox}{
    linewidth=0.4pt,
    linecolor=black!70,
    roundcorner=0pt,
    innerleftmargin=5pt,
    innerrightmargin=5pt,
    innertopmargin=6pt,
    innerbottommargin=6pt,
    skipabove=0pt,
    skipbelow=8pt,
    splittopskip=6pt,
    splitbottomskip=6pt,
    everyline=true
}

\newcounter{reviewexample}
\newcounter{reviewdefinition}

\newmdenv[style=reviewbox,backgroundcolor=green!10]{reviewexampleframe}
\newmdenv[style=reviewbox,backgroundcolor=red!10]{reviewdefinitionframe}
\newmdenv[style=reviewbox,backgroundcolor=blue!10]{reviewconditionframe}
\newmdenv[style=reviewbox,backgroundcolor=orange!10]{reviewtheoremframe}
\newmdenv[style=reviewbox,backgroundcolor=black!7]{reviewdiscussionframe}

\newcommand{\reviewboxspace}{%
    \par\addvspace{2pt}%
}

\BeforeBeginEnvironment{reviewexampleframe}{\reviewboxspace}
\BeforeBeginEnvironment{reviewdefinitionframe}{\reviewboxspace}
\BeforeBeginEnvironment{reviewconditionframe}{\reviewboxspace}
\BeforeBeginEnvironment{reviewtheoremframe}{\reviewboxspace}
\BeforeBeginEnvironment{reviewdiscussionframe}{\reviewboxspace}

\newcommand{\reviewboxheading}[2]{%
    \emergencystretch=2em\relax
    \noindent\mbox{\textbf{#1} (\textit{#2}).}%
    \par\nobreak\smallskip\noindent\ignorespaces
}

\newenvironment{examplebox}[1]{%
    \begin{reviewexampleframe}%
    \refstepcounter{reviewexample}%
    \reviewboxheading{Example~\thereviewexample}{#1}%
}{%
    \end{reviewexampleframe}%
}

\newenvironment{definitionbox}[1]{%
    \begin{reviewdefinitionframe}%
    \refstepcounter{reviewdefinition}%
    \reviewboxheading{Definition~\thereviewdefinition}{#1}%
}{%
    \end{reviewdefinitionframe}%
}

\newenvironment{formulationbox}[1]{%
    \begin{reviewdefinitionframe}%
    \reviewboxheading{Formulation}{#1}%
}{%
    \end{reviewdefinitionframe}%
}

\newenvironment{conditionbox}[1]{%
    \begin{reviewconditionframe}%
    \reviewboxheading{Sufficient condition}{#1}%
}{%
    \end{reviewconditionframe}%
}

\newenvironment{boundbox}[1]{%
    \begin{reviewconditionframe}%
    \reviewboxheading{Performance bound}{#1}%
}{%
    \end{reviewconditionframe}%
}

\newenvironment{discussionbox}{%
    \begin{reviewdiscussionframe}%
}{%
    \end{reviewdiscussionframe}%
}

\usepackage{stfloats}
\makeatletter
\def\fps@figure{tb}
\def\fps@table{tb}
\makeatother
\def\tsc#1{\csdef{#1}{\textsc{\lowercase{#1}}\xspace}}
\tsc{WGM}
\tsc{QE}

\makeatletter
\let\ps@pprintTitle\ps@plain
\makeatother
\usepackage[colorlinks=true,allcolors=blue!45!black,pdfusetitle=false]{hyperref}
\hypersetup{pdftitle={When Neural Networks Replace Controllers: A Review of Inherited Properties and Closed-Loop Guarantees},pdfauthor={Sebastián Madrigal, Antonio Visioli, Orlando Arrieta, Ramon Vilanova}}

\begin{document}
\begin{frontmatter}
\title{When Neural Networks Replace Controllers: A Review of Inherited Properties and Closed-Loop Guarantees}
\author[a]{Sebastián Madrigal\corref{cor1}}
\ead{sebastian.madrigal@uab.cat}
\author[b]{Antonio Visioli}
\author[a,c]{Orlando Arrieta}
\author[a]{Ramon Vilanova}
\cortext[cor1]{Corresponding author}
\address[a]{Universitat Autònoma de Barcelona, 08193 Bellaterra, Barcelona, Spain.}
\address[b]{University of Brescia, 25213, Brescia, Italy.}
\address[c]{University of Costa Rica, 11501-2060, San José, Costa Rica.}

\begin{abstract}
Replacing established feedback controllers with neural network (NN) policies offers opportunities for efficient implementation, although accurate policy approximation alone does not ensure the preservation of closed-loop properties. This review examines property inheritance in neural network controller replacement from a general control-theoretic perspective, addressing its formal interpretation, preservation conditions and quantitative assessment. A property-specific framework is introduced to characterize the origin, mechanism, scope, verification stage and supporting evidence of closed-loop guarantees. Within this framework, existing theoretical results and certification methods are critically examined for stability, robustness, performance and constraint satisfaction, emphasizing the roles of approximation errors, closed-loop dynamics and operating domains. Illustrative studies of proportional-integral-derivative (PID) and model predictive control (MPC) controller replacement demonstrate how different assurance mechanisms lead to distinct guarantees and certification outcomes. Particular attention is given to distinguishing teacher-based inheritance from independently established or recovered properties, as well as actual property degradation from certification conservatism and empirical observations. The work concludes by identifying challenges in scalable verification, regional guarantees and systematic approaches to preserving or recovering closed-loop properties.
\end{abstract}
\end{frontmatter}

\section{Introduction}\label{sec:Introduction}

Neural networks are increasingly used to implement feedback policies that would otherwise be implemented through conventional control laws, online optimization or more computationally demanding decision procedures. In controller replacement, one of the attractive aspects is not necessarily to redesign the control objective, but to obtain an implementation that computes rapidly, can accommodate nonlinear mappings and may be deployed under restricted computational resources. Neural approximations of model predictive control (MPC), imitation of established feedback laws such as proportional-integral-derivative (PID) controllers, and learned realizations of dynamic controllers illustrate this broader direction \cite{Alsmeier-2024,shu-2000}. However, the replacement changes the feedback element acting on the plant, even when the learned policy reproduces the teacher actions accurately over the data used for training. Its assessment must therefore concern the resulting closed-loop system rather than only the fidelity of the input-output approximation.

This distinction is consequential because stability, robustness, performance and constraint satisfaction are properties of an interconnection under specified operating assumptions. A controller may admit a Lyapunov certificate only on a particular region, tolerate a defined family of uncertainty or guarantee admissibility under a prescribed disturbance class. None of these statements follows solely from a small average policy error. Conversely, a neural network controller may retain a desired property through a certificate different from that of its teacher, or satisfy a property requirement imposed during learning without a teacher-to-network argument. The central issue is thus not whether neural policies can reproduce conventional controllers, but \emph{how the guarantees associated with established control designs can be related to, established for and meaningfully compared with those of the neural implementations.}

The connection between learning and control-theoretic assurance has a substantial history. Early studies developed stability criteria for neural-controlled systems and controller designs based on global stability or linear matrix inequalities \cite{tanaka-1996,suykens-1997,limanond-1998}. Subsequent work on approximate MPC and learned control laws has addressed stabilizing approximation, robust implementation and the verification of neural feedback \cite{hertneck-2018,paulson-2020}. More recent approaches integrate dissipativity or robustness constraints into neural synthesis, while others examine a trained policy through independent analysis or alter its deployed actions to recover required properties \cite{junnarkar-2026,hose-2025}. These developments do not all make the same type of guarantee claim. Some rely on a teacher design, others start from a prescribed specification, and still others certify or correct the neural closed-loop without relying on a teacher guarantee.

Several reviews provide complementary perspectives on this growing literature. Surveys of neural approximations for MPC emphasize accelerated optimization and controller representation \cite{gonzalez-2023}, while classifications of MPC and reinforcement learning focus on how optimization-based control is integrated with learning \cite{reiter-2026}. Broader syntheses examine tools for stability and robustness in neural feedback \cite{manchester-2026}, and verification surveys organize methods for assessing learned reinforcement-learning policies \cite{marzari-2026}. In a related but distinct setting, a recent work on Koopman-based control reviews the passage from approximation error to closed-loop guarantees \cite{strasser-2025}. These perspectives establish a substantial methodological foundation. The issue emphasized here arises when a neural network implementation is intended to replace an established controller. The provenance, logical strength and validity domain of each claimed guarantee must then be made explicit before statements of inheritance or degradation can be compared across methods.

This review develops the concept of \emph{property inheritance} from an organizational perspective for that comparison. In its strict teacher-based sense, inheritance requires a justified relation through which a guarantee of the teacher closed-loop supports a guarantee of the neural network replacement. A broader assurance perspective is also needed to accommodate property-constrained synthesis, independent post-training certification and corrective or supervisory interventions, without mislabeling all of them as teacher-to-neural transfer. The proposed property-specific profile records the origin of a requirement, the mechanism used to justify it, the neural guarantee and its scope, the stage at which assurance is established and the available evidence. The profile is a characterization of mathematical claims rather than a numerical score of controller quality; distinct properties of the same neural policy may have different, or incomparable, assurance outcomes.

\begin{figure*}[t]
\centering
\begin{tikzpicture}[
    font=\sffamily\small,
    >=Latex,
    source/.style={
        draw=black!70,
        fill=black!5,
        rounded corners=2pt,
        minimum width=15.5cm,
        minimum height=0.82cm,
        align=center,
        inner sep=5pt
    },
    route/.style={
        draw=black!65,
        fill=black!2,
        rounded corners=2pt,
        text width=6.45cm,
        minimum height=1.47cm,
        align=center,
        inner sep=5pt
    },
    cell/.style={
        draw=black!55,
        fill=white,
        rounded corners=1pt,
        text width=2.65cm,
        minimum height=0.95cm,
        align=center,
        inner sep=3pt
    },
    bottom/.style={
        draw=black!60,
        fill=black!3,
        rounded corners=2pt,
        text width=4.56cm,
        minimum height=0.80cm,
        align=center,
        inner sep=4pt
    },
    arrow/.style={
        -{Latex[length=2.2mm,width=1.6mm]},
        line width=0.75pt,
        draw=black!65,
        shorten >=1.5pt
    },
    connector/.style={
        line width=0.75pt,
        draw=black!65
    },
    callout/.style={
        draw=black!65,
        fill=black!8,
        rounded corners=2pt,
        minimum width=15.6cm,
        minimum height=0.54cm,
        align=center,
        inner sep=3pt
    }
]

\node[source] (sys) at (0,6.6) {
    \textbf{Neural Network Controller Replacement}
    \quad Teacher closed-loop $\Sigma_T$
    $\longrightarrow$ Neural network implementation $\Sigma_N$
};

\node[route] (transfer) at (-3.9,4.66) {
    \textbf{Teacher-Based Transfer}\\[2pt]
    {Verified relation $\mathcal{C}_{T\rightarrow N}$ with respect}\\[-1pt]
    {to a teacher guarantee}
};

\node[route] (synthesis) at (3.9,4.66) {
    \textbf{Property-Constrained Synthesis}\\[2pt]
    {Sufficient design conditions}\\[-1pt]
    {for neural synthesis}
};

\draw[arrow] (sys.south -| transfer.north) -- (transfer.north);
\draw[arrow] (sys.south -| synthesis.north) -- (synthesis.north);

\node[callout] (profile) at (0,2.73) {
    \textbf{Property Inheritance Profile}
    \quad $\mathfrak{H}_{\mathcal{P}}(N)$
};

\draw[arrow] (transfer.south) -- (profile.north -| transfer.south);
\draw[arrow] (synthesis.south) -- (profile.north -| synthesis.south);

\node[cell] (origin) at (-6.12,1.25) {
    $\mathcal{O}_{\mathcal{P}}$\\[-1pt]
    {\scriptsize Origin/Requirement}
};

\node[cell] (mech) at (-3.06,1.25) {
    $\mathcal{M}_{\mathcal{P}}$\\[-1pt]
    {\scriptsize Justifying Mechanism}
};

\node[cell] (guar) at (0,1.25) {
    $\mathcal{G}_N$\\[-1pt]
    {\scriptsize Guarantee and Scope}
};

\node[cell] (stage) at (3.06,1.25) {
    $\mathcal{T}_{\mathcal{P}}$\\[-1pt]
    {\scriptsize Assurance Stage}
};

\node[cell] (evid) at (6.12,1.25) {
    $\mathcal{E}_{\mathcal{P}}$\\[-1pt]
    {\scriptsize Supporting Evidence}
};

\draw[connector] (profile.south) -- (0,2.10);
\draw[connector] (-6.12,2.10) -- (6.12,2.10);

\draw[arrow] (-6.12,2.10) -- (origin.north);
\draw[arrow] (-3.06,2.10) -- (mech.north);
\draw[arrow] (0,2.10) -- (guar.north);
\draw[arrow] (3.06,2.10) -- (stage.north);
\draw[arrow] (6.12,2.10) -- (evid.north);

\node[callout] (families) at (0,-0.02) {
    \textbf{Property Families}
    \qquad Stability
    \quad $|$ \quad Robustness
    \quad $|$ \quad Performance
    \quad $|$ \quad Constraints
};

\draw[arrow] (origin.south) -- (families.north -| origin.south);
\draw[arrow] (mech.south) -- (families.north -| mech.south);
\draw[arrow] (guar.south) -- (families.north -| guar.south);
\draw[arrow] (stage.south) -- (families.north -| stage.south);
\draw[arrow] (evid.south) -- (families.north -| evid.south);

\node[bottom] (pres) at (-5.28,-1.62) {
    \textbf{Preservation Conditions}\\[-1pt]
    {\scriptsize Section~\ref{sec:Preservation}}
};

\node[bottom] (cert) at (0,-1.62) {
    \textbf{Illustrative Assessment}\\[-1pt]
    {\scriptsize Section~\ref{sec:Certification}}
};

\node[bottom] (deg) at (5.28,-1.62) {
    \textbf{Degradation and Evidence}\\[-1pt]
    {\scriptsize Section~\ref{sec:Degradation}}
};

\draw[connector] (families.south) -- (0,-0.74);
\draw[connector] (-5.28,-0.74) -- (5.28,-0.74);

\draw[arrow] (-5.28,-0.74) -- (pres.north);
\draw[arrow] (0,-0.74) -- (cert.north);
\draw[arrow] (5.28,-0.74) -- (deg.north);

\end{tikzpicture}
\caption{Framework for assessing closed-loop guarantees in neural
network controller replacement. The two upper branches distinguish
teacher-based transfer and property-constrained synthesis.}
\label{fig:intro_inheritance_framework}
\end{figure*}
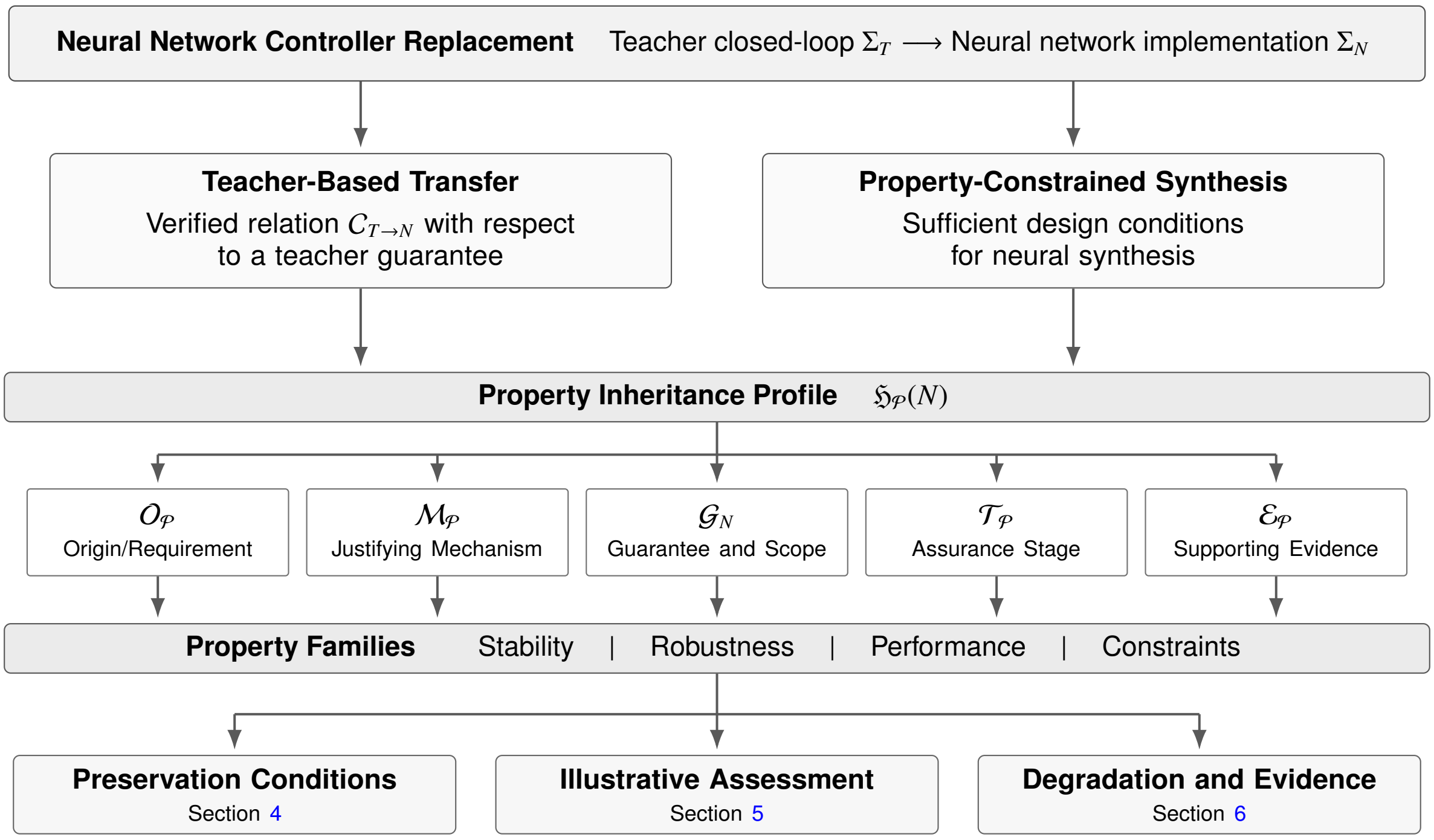

Figure~\ref{fig:intro_inheritance_framework} organizes the literature around two principal lines of argument for establishing neural closed-loop guarantees. Teacher-based transfer relies on a verified relation to a teacher guarantee \cite{hertneck-2018,fabiani-2024,Madrigal-2026f}, whereas property-constrained synthesis enforces sufficient conditions for a prescribed property \cite{junnarkar-2026,pauli-2022}. Independent post-training verification can assess either type of controller and may also establish a guarantee for a policy learned without formal training constraints. Corrective and supervisory mechanisms provide further assurance for the resulting implemented interconnection. These procedures are captured by the mechanism, stage and evidence components of the profile. The lower part of the figure links this classification to the preservation conditions, certification illustrations and degradation analysis developed in the review.

The scope is general with respect to teacher-controller architecture and learning method, but the principal replacement considered is a learned policy used in a feedback interconnection. Dynamic teacher controllers and learned controllers with memory can be addressed through augmented closed-loop states; certification of a corrected, projected or runtime-supervised controller must refer to the action actually applied to the plant. Rather than surveying each learning architecture separately, the review concentrates on the conditions under which closed-loop properties are preserved, the evidence by which they are established and the limits of comparisons between teacher and neural guarantees.

\subsection{Contributions}\label{subsec:introduction_contributions}

The main contributions of this review are summarized as follows:
\begin{itemize}
\item A property-specific framework for characterizing closed-loop guarantees according to their origin, justifying mechanism, scope, assurance stage and supporting evidence, while distinguishing teacher-based inheritance from independent certification and property recovery.
\item A critical examination of preservation conditions and certification methods for stability, robustness, performance and constraint satisfaction, illustrated through neural network replacements of PID and MPC controllers.
\item An assessment of property degradation that separates changes in closed-loop behavior from certification conservatism and empirical observations and identifies remaining research challenges.
\end{itemize}

The purpose of this review is not to examine why conventional controllers should be replaced by neural networks, but to organize and unify the emerging body of literature addressing closed-loop guarantees associated with such replacements. The work proceeds from the mathematical formulation of controller replacement and its approximation errors in Section~\ref{sec:neural_replacement} to the definition and ordering of property-specific guarantees in Section~\ref{sec:PropertyInheritance}. Section~\ref{sec:Preservation} reviews preservation conditions for stability, robustness, performance and constraints. Section~\ref{sec:Certification} applies the resulting vocabulary to representative certification approaches and evaluates them using the inheritance profile. Section~\ref{sec:Degradation} then separates changes in underlying closed-loop properties from changes in certified bounds and observed behavior, before Section~\ref{sec:conclusions} presents the concluding remarks. In this way, the review aims to make the meaning and evidential basis of closed-loop assurance traceable when conventional control laws are replaced by neural policies.

\section{Neural Network Controller Replacement}\label{sec:neural_replacement}

Neural network controller replacement has been developed alongside the broader field of neural control. Early studies explored learned nonlinear feedback mappings \cite{narendra-1990,levin-1993}, while neural approximations of receding-horizon regulators provided a route from an existing optimization-based control law to faster online evaluation \cite{cattaneo-2005,parisini-1995,parisini-2002}. Related developments considered neural approximations of explicit constrained MPC laws \cite{haimovich-2003} and non-neural approximations of predictive control with stability or performance considerations \cite{johansen-2003,canale-2008}. These approaches should be distinguished from training a neural predictive controller directly to minimize a control objective without first generating a teacher policy to imitate, as investigated in \cite{akesson-2006}.

More recent implementations include neural surrogates of robust nonlinear MPC \cite{lucia-2018} and supervised approximations of computationally demanding long-horizon MPC policies subject to Lyapunov-based constraints \cite{khodaverdian-2025}. For certain continuous piecewise-affine explicit MPC laws, appropriately constructed ReLU networks admit an exact functional representation \cite{karg-2020}; exact representability, however, does not establish that training on finite data recovers the same policy. Methods for bounding discrepancies between neural and MPC control actions address another part of this problem \cite{drummond-2022}. The mathematical distinction among policy representation, approximation error and closed-loop behavior is made explicit below.

\subsection{Teacher and Learned Controllers}\label{subsec:reference_learned}

Consider the discrete-time plant model
\begin{equation}\label{eq:replacement_plant}
x_{k+1}=f(x_k,u_k,w_k),
\end{equation}
where $x_k\in\mathcal X\subseteq\mathbb R^{n}$ is the plant state, $u_k\in\mathbb R^{m}$ is the applied control action and $w_k\in\mathcal W$ denotes disturbances or modeled uncertainty. Let $\kappa_T:\mathcal D\to\mathbb R^{m}$ be a teacher policy on an operating domain $\mathcal D\subseteq\mathcal X$, and let $\pi_\theta:\mathcal D\to\mathbb R^{m}$ be its neural replacement. The teacher may be based on PID control, linear quadratic regulator (LQR) design, MPC or any other established feedback control methodology. Initially, static state-feedback policies are considered, with both controllers using the same state information and acting on the same plant, so that only the feedback law is replaced. Dynamic controllers are subsequently accommodated through augmented closed-loop realizations. The corresponding closed-loop maps are
\begin{equation}\label{eq:replacement_closedloop}
\begin{aligned}
F_T(x,w)&=f\bigl(x,\kappa_T(x),w\bigr),\\
F_N(x,w)&=f\bigl(x,\pi_\theta(x),w\bigr).
\end{aligned}
\end{equation}
The neural policy is not guaranteed to preserve the admissibility of the teacher actions. Thus, even when both maps are well defined on $\mathcal D$, their closed-loop trajectories are not necessarily confined to the same admissible operating region.

This formulation describes \emph{policy-level replacement}, in which the neural network directly produces the action otherwise computed by the teacher controller. It encompasses imitation from teacher state-action pairs and networks constructed to represent an explicit control law. Related approaches that approximate MPC value functions, rather than the action map itself, require a further decision mechanism to generate the applied input \cite{chatzikiriakos-2024}. The guarantees of such implementations concern their complete feedback interconnection, not necessarily the neural approximation in isolation.

Static state feedback provides a common setting for comparing the two maps, but it does not constrain the framework to memoryless controllers. A PID controller with integral and filtered-derivative states, an output-feedback compensator or a recurrent neural network controller can be represented using internal controller states $z_k^j$ as
\begin{equation}\label{eq:replacement_dynamic_controller}
\begin{aligned}
y_k^j&=h_p(x_k^j),\\
z_{k+1}^j&=g_j(z_k^j,y_k^j),\\
u_k^j&=h_j(z_k^j,y_k^j),\qquad j\in\{T,N\}.
\end{aligned}
\end{equation}
In this case, comparisons require compatible measurements and initial conditions, together with an appropriate relationship between controller states if their dimensions or interpretations differ. The analysis that follows uses static policies for clarity. However, the same distinctions apply to suitably augmented closed-loop dynamics.

If $\pi_\theta(x)=\kappa_T(x)$ for all $x\in\mathcal D$, then $F_N(x,w)=F_T(x,w)$ throughout that domain for every common admissible disturbance. With identical initial conditions and disturbance realizations, the resulting trajectories coincide for as long as they remain in $\mathcal D$. This exact equivalence case provides a benchmark against which approximate replacement can be understood.

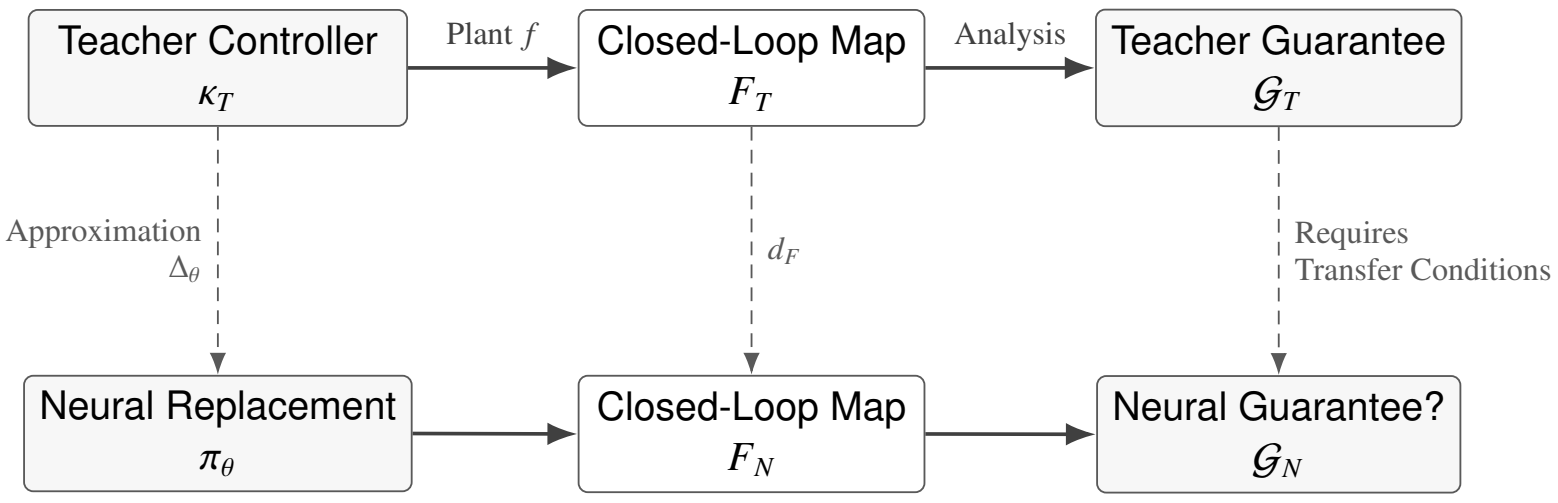
\begin{figure*}
\centering
\resizebox{0.60\textwidth}{!}{%
\begin{tikzpicture}[
  font=\sffamily\small,
  >=Latex,
  node distance=9mm and 12mm,
  controller/.style={draw=black!65,rounded corners=2pt,minimum width=2.9cm,minimum height=0.85cm,align=center,fill=black!3},
  dynamic/.style={draw=black!65,rounded corners=2pt,minimum width=2.65cm,minimum height=0.85cm,align=center},
  guarantee/.style={draw=black!65,rounded corners=2pt,minimum width=2.35cm,minimum height=0.85cm,align=center,fill=black!3},
  flowarrow/.style={->,thick,black!75},
  relation/.style={->,densely dashed,black!65}
]

\node[controller] (t) {Teacher Controller\\$\kappa_T$};
\node[dynamic,right=13mm of t] (ft) {Closed-Loop Map\\$F_T$};
\node[guarantee,right=13mm of ft] (gt) {Teacher Guarantee\\$\mathcal G_T$};

\node[controller,below=19mm of t] (n) {Neural Replacement\\$\pi_\theta$};
\node[dynamic,below=19mm of ft] (fn) {Closed-Loop Map\\$F_N$};
\node[guarantee,below=19mm of gt] (gn) {Neural Guarantee?\\$\mathcal G_N$};

\draw[flowarrow] (t.east) -- node[above,font=\scriptsize] {Plant $f$} (ft.west);
\draw[flowarrow] (ft.east) -- node[above,font=\scriptsize] {Analysis} (gt.west);
\draw[flowarrow] (n.east) -- (fn.west);
\draw[flowarrow] (fn.east) -- (gn.west);

\draw[relation] (t.south) -- node[left,font=\scriptsize,align=right] {Approximation\\$\Delta_\theta$} (n.north);
\draw[relation] (ft.south) -- node[right,font=\scriptsize] {$d_F$} (fn.north);
\draw[relation] (gt.south) -- node[right,font=\scriptsize,align=left] {Requires\\Transfer Conditions} (gn.north);

\end{tikzpicture}%
}
\caption{Teacher and neural feedback implementations with their closed-loop maps and property guarantees. Dashed arrows indicate the policy and map discrepancies and the conditional nature of guarantee transfer.}
\label{fig:controller_replacement_scheme}
\end{figure*}

Figure~\ref{fig:controller_replacement_scheme} summarizes the relation between the teacher and neural feedback implementations. The horizontal arrows connect each control law to its closed-loop map and the corresponding guarantee assessment. The vertical dashed arrows distinguish the policy discrepancy $\Delta_\theta$, the induced map discrepancy $d_F$ and the additional conditions needed to transfer a teacher guarantee to the neural closed-loop. In particular, this latter transfer is not a consequence of approximation accuracy alone.

\subsection{Closed-Loop Dynamics and Approximation}\label{subsec:replacement_errors}

Throughout this work, signed discrepancies are expressed as the neural quantity minus its teacher counterpart, representing the change introduced by controller replacement relative to the teacher. Accordingly, the policy discrepancy at a common state is
\begin{equation}\label{eq:replacement_policy_error}
\Delta_\theta(x)=\pi_\theta(x)-\kappa_T(x).
\end{equation}
Training commonly measures this difference on finite samples or in expectation under a state distribution $\mu$, for example through $\mathbb E_{x\sim\mu}[\|\Delta_\theta(x)\|^2]$. In contrast, a closed-loop argument may require a uniform estimate, $\varepsilon_{\mathcal D}$, on a specified region,
\begin{equation}\label{eq:replacement_uniform_error}
\varepsilon_{\mathcal D}=\sup_{x\in\mathcal D}\|\Delta_\theta(x)\|.
\end{equation}
A small expected error does not by itself imply a small value of $\varepsilon_{\mathcal D}$. Furthermore, neither quantity describes how rapidly the policy discrepancy varies across neighboring states, which can matter, for example, for equilibrium stability. At the level of the plant, the difference between the closed-loop maps evaluated at the same state and disturbance is
\begin{equation}\label{eq:replacement_map_error}
d_F(x,w)=F_N(x,w)-F_T(x,w).
\end{equation}
For an input-affine plant $f(x,u,w)=f_0(x,w)+B(x,w)u$, this difference satisfies $d_F(x,w)=B(x,w)\Delta_\theta(x)$. More generally, if $f$ is uniformly Lipschitz in $u$ with constant $L_u$ over the relevant state, disturbance and input domains, then
\begin{equation}\label{eq:replacement_input_bound}
\|d_F(x,w)\|\leq L_u\|\Delta_\theta(x)\|.
\end{equation}
The plant's input sensitivity therefore mediates the effect of a certified policy-error bound on the closed-loop map.

A further distinction arises between the one-step mismatch and the evolution of separate trajectories. Let $x_k^T$ and $x_k^N$ denote states generated under the same disturbance sequence, and set $e_k=x_k^N-x_k^T$. Adding and subtracting $F_T(x_k^N,w_k)$ yields the identity
\begin{equation}\label{eq:replacement_trajectory_identity}
e_{k+1}=[F_T(x_k^N,w_k)-F_T(x_k^T,w_k)]+d_F(x_k^N,w_k).
\end{equation}
The first term captures the propagation of state discrepancies through the teacher dynamics; the second captures the closed-loop mismatch introduced by controller replacement at the state visited by the neural closed-loop system. This decomposition also exposes the distribution-shift issue in imitation learning, since teacher-generated training states do not necessarily coincide with those encountered by the learned closed-loop system \cite{ross-2010,simchowitz-2025}.

To illustrate, suppose both trajectories remain in a common invariant domain, the teacher map is contractive there with a factor $0\leq\lambda<1$ for each common disturbance, and $\|d_F(x,w)\|\leq\delta_F$ throughout that domain. It then follows that
\begin{equation}\label{eq:replacement_trajectory_bound}
\|e_k\|\leq\lambda^k\|e_0\|+\frac{1-\lambda^k}{1-\lambda}\,\delta_F.
\end{equation}
This estimate controls the separation between trajectories under the stated assumptions. It does not, on its own, establish asymptotic stability of the neural closed-loop at the teacher equilibrium, nor does it guarantee constraint satisfaction or an inherited performance bound.

\subsection{From Imitation to Guarantees}\label{subsec:replacement_to_guarantees}
Accurate policy imitation does not necessarily imply preservation of the closed-loop properties of the teacher. Establishing such guarantees requires examining how the approximation error interacts with the feedback dynamics. The following example illustrates this distinction.
\begin{examplebox}{Small Error, Loss of Stability}
Consider the plant and teacher law
\begin{equation}\label{eq:replacement_example_plant}
x_{k+1}=\tfrac12 x_k+u_k,\qquad\kappa_T(x)=0.
\end{equation}
The teacher closed-loop, $x_{k+1}^T=\tfrac12x_k^T$, has a globally exponentially stable equilibrium at the origin. For any $\varepsilon>0$, define a replacement using two ReLU units,
\begin{equation}\label{eq:replacement_example_policy}
\pi_\varepsilon(x)=2\sigma(x)-2\sigma\!\left(x-\tfrac\varepsilon2\right),\quad\sigma(s)=\max\{0,s\}.
\end{equation}
The neural policy is zero for $x\leq0$, equals $2x$ for $0<x<\varepsilon/2$ and saturates at $\varepsilon$ for $x\geq\varepsilon/2$. In particular, $\pi_\varepsilon(0)=\kappa_T(0)=0$, while
\begin{equation}\label{eq:replacement_example_error}
\sup_{x\in\mathbb R}\bigl|\pi_\varepsilon(x)-\kappa_T(x)\bigr|=\varepsilon.
\end{equation}
The resulting neural closed-loop map is
\begin{equation}\label{eq:replacement_example_map}
F_N(x)=\begin{cases}
\tfrac12x, & x\leq0,\\[2ex]
\tfrac52x, & 0<x<\varepsilon/2,\\[2ex]
\tfrac12x+\varepsilon, & x\geq\varepsilon/2.
\end{cases}
\end{equation}
Although the origin remains an equilibrium, it is not Lyapunov stable. Every sufficiently small positive initial state grows by a factor of $5/2$ until the trajectory reaches at least $\varepsilon/2$, regardless of how close to zero it starts. The upper branch then admits a second equilibrium at $x=2\varepsilon$, toward which these trajectories converge. Hence, arbitrarily small uniform policy error can coexist with instability of the original equilibrium, even when the neural policy reproduces the teacher action exactly at that point.
\end{examplebox}

This loss of stability does not contradict a uniform bound on trajectory deviation. Since the teacher map is globally contractive with $\lambda=1/2$ and $|d_F(x)|\leq\varepsilon$ for all $x$, Eq.~\eqref{eq:replacement_trajectory_bound} gives $|x_k^N-x_k^T|\leq2\varepsilon(1-2^{-k})$ for identical initial states. The trajectories can therefore remain uniformly close even though the original equilibrium is unstable under neural feedback. The local slope of the policy mismatch is two on $(0,\varepsilon/2)$ for every $\varepsilon>0$; reducing the uniform error does not reduce that slope. The example separates approximation amplitude from local regularity, an issue also reflected in stability analyses of piecewise-affine neural network controllers \cite{fabiani-2022}. It further shows that proximity to a teacher trajectory and preservation of its equilibrium stability are logically distinct statements.

\section{Property Inheritance in Neural Control}\label{sec:PropertyInheritance}

A control-theoretic characterization of property inheritance focuses on closed-loop guarantees rather than controller architectures or learning procedures alone. Stability, robustness, performance or constraint satisfaction must be examined under specified operating domains, uncertainty assumptions and quantitative requirements. This perspective distinguishes teacher-based inheritance from independently established neural guarantees and accounts for the stages at which they are obtained or verified.
\subsection{Formal Definition of Inheritance}\label{subsec:inheritance_definition}
Before formalizing property inheritance, a distinction between properties, guarantees, certification and certificates is required.
\begin{discussionbox}
\reviewboxheading{Terminology}{Properties and Guarantees}
\begin{itemize}
    \item \textbf{Property:} A mathematical characteristic of a closed-loop system, such as stability, robustness or constraint satisfaction.
    \item \textbf{Guarantee:} A precise statement of property satisfaction under specified assumptions, operating conditions and, when applicable, quantitative requirements.
    \item \textbf{Certification:} The process of establishing the validity of a guarantee through rigorous analytical or computational arguments.
    \item \textbf{Certificate:} A mathematical witness or proof establishing the validity of a guarantee.
\end{itemize}
For example, asymptotic stability is a property, asymptotic stability over a specified region is a guarantee, Lyapunov analysis is a certification method and a Lyapunov function satisfying the required conditions provides a certificate.
\end{discussionbox}
\begin{definitionbox}{Closed-Loop Guarantee}
Let $\Sigma_T$ and $\Sigma_N$ denote the closed-loop systems resulting from the interconnection of the plant with the teacher and neural controllers, respectively. A property such as stability, disturbance attenuation or constraint satisfaction becomes a meaningful guarantee only once its admissible conditions and required behavior are specified. For a property class $\mathcal P$, we represent a closed-loop guarantee as
\begin{equation}\label{eq:inheritance_guarantee}
\mathcal G_j=\bigl(\mathcal P,\mathcal D_j,\mathfrak W_j,\gamma_j\bigr),\quad j\in\{T,N\},
\end{equation}
where $\mathcal D_j$ is a set of admissible initial conditions, $\mathfrak W_j$ is the prescribed class of disturbance sequences and $\gamma_j$ contains the requirements defining the property. These requirements specify, as appropriate, an equilibrium or target set, a convergence rate, a performance threshold or a time horizon. Any probability measure and associated quantifiers also belong to the specification when a guarantee is probabilistic. A disturbance-free claim corresponds to a class containing only the zero sequence. Let $\Sigma_j$, with $j\in\{T,N\}$, denote the closed-loop system resulting from the interconnection of the plant with the corresponding teacher or neural controller. The notation $\Sigma_j\models\mathcal G_j$ indicates that the closed-loop system satisfies the specified guarantee under its associated assumptions. This relation expresses property satisfaction independently of the certificate or proof technique used to establish it.
\end{definitionbox}

A guarantee is consequently more informative than an isolated numerical bound. A certified decay rate must be accompanied by its domain of validity, while an induced-gain requirement depends on the specified input, output and disturbance spaces. Similarly, finite-horizon constraint satisfaction and forward invariance over an unbounded horizon express different assurances. The role of $\mathcal P$ is to identify a property family, whereas $\gamma_j$ describes the precise claim within that family. Asymptotic convergence to an equilibrium and convergence to a residual neighborhood may thus both concern stability, but they are not equivalent statements.

\begin{formulationbox}{Teacher-Based Inheritance}
For a neural network controller replacing an established teacher, one pathway is \emph{teacher-based inheritance}. For a given pair of guarantees $\mathcal G_T$ and $\mathcal G_N$, let $\mathcal C_{T\rightarrow N}\subseteq\mathfrak S\times\mathfrak S$ denote a binary relation on the class $\mathfrak S$ of closed-loop systems, encoding sufficient conditions under which a known teacher guarantee supports the establishment of a neural guarantee. The logical structure of inheritance is then expressed as
\begin{equation}\label{eq:inheritance_transfer}
\left.\begin{aligned}
\Sigma_T&\models\mathcal G_T,\\
(\Sigma_T,\Sigma_N)&\in\mathcal C_{T\rightarrow N}
\end{aligned}\right\}
\Longrightarrow\Sigma_N\models\mathcal G_N.
\end{equation}
\end{formulationbox}
The relation may involve approximation-error bounds, plant sensitivities, compatible controller states, invariant sets or closed-loop input-output comparisons. Its validity must be established for the property and operating conditions under consideration. Equation~\eqref{eq:inheritance_transfer} is not a universal preservation theorem. In particular, $\mathcal C_{T\rightarrow N}$ cannot simply assume the neural guarantee that the argument is intended to establish. A proof may use an existing Lyapunov certificate or another consequence of the teacher design, but it must justify why the relationship remains sufficient after replacement. Such cross-system reasoning also underlies robust stabilization results for neural approximations of established feedback laws \cite{fabiani-2024}.

\begin{examplebox}{Performance Transfer}
An example concerning a performance guarantee illustrates how a teacher guarantee can be transferred to a neural network controller. Suppose the teacher closed-loop system satisfies
\begin{equation}\label{eq:inheritance_reference_cost}
J_T(x_0,\mathbf w)\leq\bar J_T,\quad \forall(x_0,\mathbf w)\in\mathcal D_T\times\mathfrak W_T.
\end{equation}
where $J_T$ is a prescribed performance index for the teacher closed-loop system and $\bar J_T$ is its guaranteed upper bound. Suppose the neural network controller operates over subsets of the teacher domain and disturbance class, and a verified closed-loop comparison establishes
\begin{equation}\label{eq:inheritance_cost_transfer}
\begin{aligned}
&\mathcal D_N\subseteq\mathcal D_T,\qquad
\mathfrak W_N\subseteq\mathfrak W_T,\\
&J_N(x_0,\mathbf w)-J_T(x_0,\mathbf w)\leq\eta,
\quad \forall(x_0,\mathbf w)\in\mathcal D_N\times\mathfrak W_N.
\end{aligned}
\end{equation}
Here, $\eta\geq0$ bounds the additional cost incurred by the neural replacement. Combining these conditions yields
\begin{equation}\label{eq:inheritance_neural_cost}
J_N(x_0,\mathbf w)\leq\bar J_T+\eta,
\quad \forall(x_0,\mathbf w)\in\mathcal D_N\times\mathfrak W_N.
\end{equation}
The resulting guarantee may be weaker than the teacher specification through a less restrictive performance bound or a reduced operating domain. Importantly, this conclusion relies on a justified relationship between the closed-loop costs rather than on policy approximation accuracy alone. Whether the required conditions are established during training or verified afterward does not alter the teacher-based nature of the transfer argument.
\end{examplebox}

\begin{formulationbox}{Property-Constrained Synthesis}
A second route to closed-loop assurance is \emph{property-constrained synthesis}. Here, the starting point is a control-theoretic requirement rather than an identified teacher guarantee. Consider a set $\Theta_{\mathcal P}^{\mathrm{cert}}$ of neural parameters satisfying, for example, sufficient stability, dissipativity or robustness conditions under plant and interconnection assumptions $\mathcal A_{\mathcal P}$. The corresponding implication is:
\begin{equation}\label{eq:inheritance_embedding}
\mathcal A_{\mathcal P}\ \land\
\theta\in\Theta_{\mathcal P}^{\mathrm{cert}}
\quad\Longrightarrow\quad
\Sigma_N(\theta)\models\mathcal G_N.
\end{equation}
\end{formulationbox}
The certified parameter set may be constructed through linear matrix inequalities, integral quadratic constraints, invariant-set requirements or other sufficient conditions. The implication is meaningful only if those conditions are valid for the implemented plant and the final controller parameters are shown to satisfy them. A design procedure that merely penalizes violations of a control-theoretic requirement does not in general establish Eq.~\eqref{eq:inheritance_embedding}. Projection-based synthesis with dissipativity constraints provides an example of guarantees imposed through the learning procedure \cite{junnarkar-2026}. Training under semidefinite constraints provides a related mechanism for restricting neural parameterizations, although a network-level constraint must still be connected to a closed-loop statement before it can serve as a control certificate \cite{pauli-2022}.

\begin{discussionbox}
\reviewboxheading{Discussion}{Inheritance versus Certification}
The two implications distinguish the provenance of a guarantee since teacher-based inheritance relies on an established teacher property, whereas property-constrained synthesis derives a guarantee from requirements at design stage without necessarily relying on a teacher. These two routes do not exhaust the possibilities for verification, since an independently trained neural policy may be certified directly after training, even when neither a transfer relation nor property-constrained synthesis has been employed. Independent verification may also strengthen or qualify guarantees arising from either route, with its role depending on the property and supporting evidence rather than solely on the learning procedure.
\end{discussionbox}

Guarantees need not reuse the teacher certificate. A neural replacement may satisfy a teacher stability requirement through a different Lyapunov function, provided the necessary relationship between the closed-loop systems is justified. When projection, filtering or runtime supervision changes the control action, the resulting guarantee applies to the composite interconnection; it does not automatically apply to the unmodified neural policy. Architectures that enforce invariance or contractivity further illustrate the need to specify the implemented control law \cite{markolf-2025}.

Several mechanisms may apply to the same controller. For example, teacher imitation and constrained synthesis can be combined with an independent post-training assessment. Their certificates may concern different properties or operating regions and must therefore be interpreted separately. Combining valid claims does not, by itself, enlarge a certified domain or strengthen a robustness margin.

\subsection{Inherited Properties and Guarantees}\label{subsec:inherited_properties}

The formal implications in Eqs.~\eqref{eq:inheritance_transfer} and \eqref{eq:inheritance_embedding} are common structures for reasoning about guarantees, but neither the admissible conditions nor the conclusions are universal across property classes. Teacher transfer and constrained synthesis may establish a similar behavioral requirement through different proofs. The property under consideration determines what must be retained, what may change and which comparisons are meaningful.

For stability, the specification identifies the equilibrium or invariant set, the admissible initial conditions, the disturbance class and the required convergence behavior. A guarantee of asymptotic stability at the origin cannot be replaced without qualification by boundedness or convergence to a neighborhood. The latter may offer useful practical assurances, but it does not establish the same long-term property. A neural network controller certified on a subset of the teacher's region of attraction likewise has a restricted guarantee, even if simulations suggest satisfactory behavior elsewhere. Teacher-based analysis may preserve an existing convergence argument by bounding the effect of approximation, whereas constrained synthesis may restrict the controller parameters so that a Lyapunov decrease condition holds directly. The resulting certificate must specify whether stability is local or global and whether its conclusions survive the stated disturbances.

Robustness requires an explicit perturbation model and feedback interconnection. Nominal stability does not imply preservation of gain and phase margins, disk margins or disturbance-attenuation requirements, and numerical margins are comparable only under compatible uncertainty definitions and operating assumptions. This comparability issue also arises in conventional control, where different PID tuning rules may yield designs with different robustness margins and disturbance-attenuation levels. In particular, a certificate for a local realization cannot be interpreted as a guarantee for the complete nonlinear neural network controller.

Performance guarantees concern accumulated cost, tracking accuracy, regulation error or closed-loop input-output gain. A bound obtained under one horizon or disturbance distribution cannot be compared directly with a bound involving different quantifiers. In teacher-based analysis, the same cost functional can be evaluated under the teacher and neural dynamics, as in Eq.~\eqref{eq:inheritance_cost_transfer}. Property-constrained learning may instead impose a dissipation inequality or induced-gain bound without evaluating a particular teacher trajectory. The training objective is not necessarily the certified performance criterion, so a worst-case cost bound requires an argument connecting the two.

Safety concerns admissibility of closed-loop states and actions. For a safe state set $\mathcal X_{\mathrm{safe}}$, an input set $\mathcal U$ and a horizon $H$, a representative requirement for $j\in\{T,N\}$ is
\begin{equation}\label{eq:inheritance_safety}
\begin{aligned}
x_k^j&\in\mathcal X_{\mathrm{safe}},&& k=0,\ldots,H,\\
u_k^j&\in\mathcal U,&& k=0,\ldots,H-1.
\end{aligned}
\end{equation}
These conditions are required for all initial conditions and disturbances covered by the specification. This differs from recursive feasibility in MPC, which requires the predictive optimization problem to remain feasible at each subsequent sampling instant under closed-loop operation. A learned policy may violate a hard input constraint at an isolated state even when its average approximation error is small. Alternatively, safety can be enforced by architecture or runtime modification, in which case the claim applies to the actual control action delivered to the plant. Sound reachable-set overapproximations provide another route to verifying safety for a trained neural closed-loop, with conclusions tied to the specified initial set, disturbance model and horizon \cite{everett-2021}. A finite-sample observation of no violations constitutes weaker evidence than a verified universal safety statement.

These property classes reveal why the provenance and timing of assurance must not be confused with its strength. A post-training verification may yield a rigorous regional stability guarantee, while training under a sufficient Lyapunov condition may provide a stronger one on the same domain. The converse may also occur. Neither timing nor method family determines the outcome without examining the precise assumptions and conclusions. Similarly, a controller may satisfy stability, robust attenuation and input admissibility through different certificates that apply to distinct operating conditions. Each claim must therefore retain its own specification rather than being absorbed into a generic statement that the neural network controller is guaranteed.

\subsection{Degrees of Property Preservation}\label{subsec:inheritance_degrees}
Property preservation is not necessarily a binary outcome. Its characterization requires a systematic comparison of the strength and scope of teacher and neural guarantees.
\begin{definitionbox}{Ordering of Guarantees}
When a teacher guarantee is available, preservation may be exact, relaxed or incomparable across different aspects of the specification. The strength of a requirement cannot generally be represented by a single numerical axis because it depends on the domain, uncertainty class, horizon and quantitative threshold. To express this point formally, consider compatible guarantees belonging to the same property family and interpreted over a common class $\mathfrak S$ of closed-loop systems. Define
\begin{equation}\label{eq:inheritance_preorder}
\mathcal G_a\succeq\mathcal G_b
\quad\Longleftrightarrow\quad
\forall\Sigma\in\mathfrak S,\;
\Sigma\models\mathcal G_a\ \Rightarrow\ \Sigma\models\mathcal G_b.
\end{equation}
The relation is reflexive and transitive. It need not be antisymmetric because differently formulated specifications may be logically equivalent; identifying such equivalences yields a partial order. Two guarantees can be incomparable if, for example, one allows a larger disturbance class but a smaller initial-state domain. This ordering describes the logical strength of a guarantee and does not rank the computational efficiency or conservatism of the methods used to establish it.
\end{definitionbox}

For teacher-based inheritance, exact preservation is established when a valid transfer argument certifies the teacher specification or one that logically implies it. Relaxed preservation applies when the transferred statement remains within a meaningful property family but is weaker in an explicitly identified respect. A smaller certified region, a larger upper bound on a common cost or a nonzero ultimate bound are different forms of relaxation. They should not be reduced to an unspecified percentage of inherited stability. A third outcome arises when the transferred guarantee improves one aspect of the teacher specification while weakening another. The two statements may then be incomparable rather than simply better or worse.

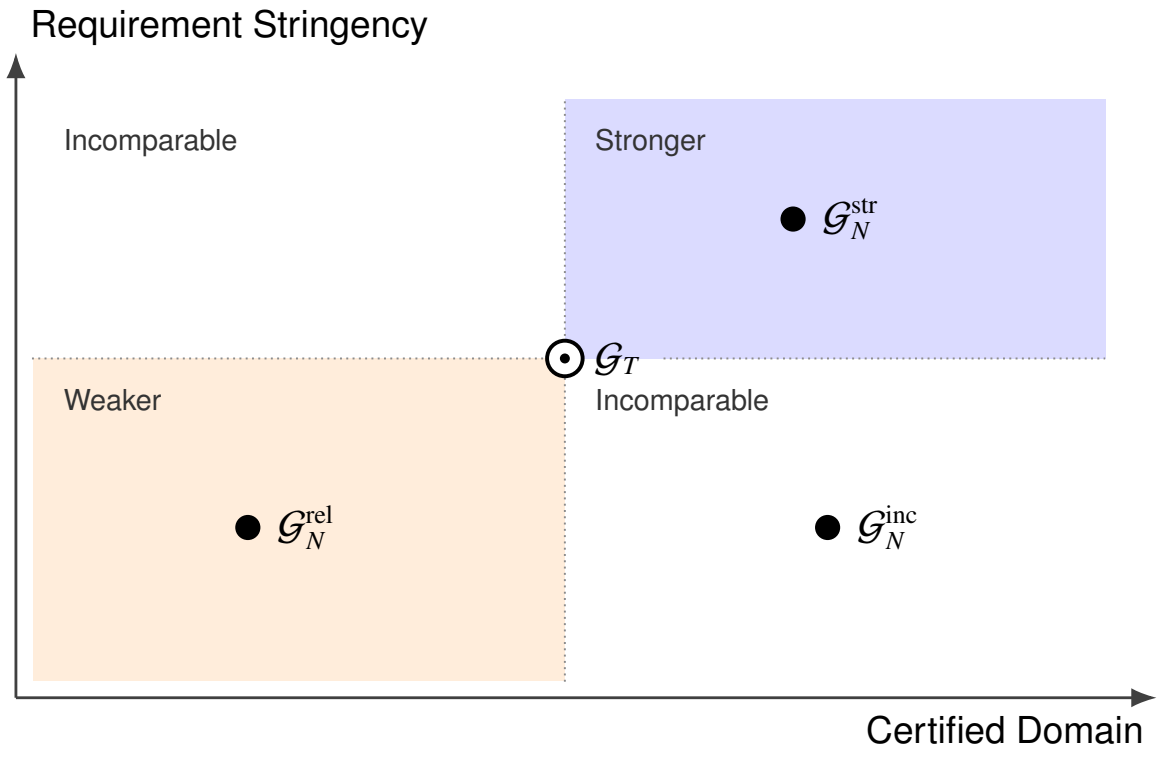
\begin{figure}
\centering
\resizebox{0.91\linewidth}{!}{%
\begin{tikzpicture}[
    x=1cm,y=1cm,
    font=\sffamily\scriptsize,
    >=Latex,
    axis/.style={->,draw=black!75,line width=0.65pt},
    guide/.style={densely dotted,draw=black!45,line width=0.45pt},
    point/.style={circle,fill=black,draw=black,minimum size=5.4pt,inner sep=0pt},
    refpoint/.style={circle,draw=black,line width=0.9pt,fill=white,minimum size=8.2pt,inner sep=0pt},
    regionlabel/.style={font=\sffamily\scriptsize,text=black!80,anchor=north west,inner sep=0pt},
    mathlabel/.style={font=\small,anchor=west,inner sep=0pt}
]
\def\xmid{4.45}
\def\ymid{2.75}
\def\xend{8.83}
\def\yend{4.85}

\fill[orange!14] (0.14,0.14) rectangle (\xmid,\ymid);
\fill[blue!14] (\xmid,\ymid) rectangle (\xend,\yend);

\draw[axis] (0,0) -- (9.25,0);
\draw[axis] (0,0) -- (0,5.23);
\node[font=\sffamily\small,anchor=north east,inner sep=0pt] at (9.15,-0.14) {Certified Domain};
\node[font=\sffamily\small,anchor=south west,inner sep=0pt] at (0.11,5.28) {Requirement Stringency};

\draw[guide] (\xmid,0.13) -- (\xmid,\yend);
\draw[guide] (0.13,\ymid) -- (4.31,\ymid);
\draw[guide] (5.25,\ymid) -- (\xend,\ymid);

\node[regionlabel] at (0.38,4.61) {Incomparable};
\node[regionlabel] at (4.69,4.61) {Stronger};
\node[regionlabel] at (0.38,2.51) {Weaker};
\node[regionlabel] at (4.69,2.51) {Incomparable};

\node[refpoint] at (\xmid,\ymid) {};
\fill (\xmid,\ymid) circle (1.15pt);
\node[mathlabel] at (4.69,2.75) {$\mathcal G_T$};

\node[point] at (1.88,1.38) {};
\node[mathlabel] at (2.12,1.38) {$\mathcal G_N^{\mathrm{rel}}$};

\node[point] at (6.30,3.88) {};
\node[mathlabel] at (6.54,3.88) {$\mathcal G_N^{\mathrm{str}}$};

\node[point] at (6.58,1.38) {};
\node[mathlabel] at (6.82,1.38) {$\mathcal G_N^{\mathrm{inc}}$};
\end{tikzpicture}%
}
\caption{Illustrative ordering of guarantees by domain and requirement strength.}
\label{fig:guarantee_comparison}
\end{figure}

Figure~\ref{fig:guarantee_comparison} illustrates this ordering for a single performance requirement with nested initial-state domains and fixed disturbance and horizon assumptions. A larger certified domain and a more stringent requirement both strengthen the statement. Improvements in one direction coupled with reductions in the other need not produce a logical implication.

For property-constrained synthesis, comparison with a particular teacher is not always defined. A neural network controller may satisfy a target guarantee imposed through a design constraint without any teacher guarantee $\mathcal G_T$. It is then appropriate to report satisfaction of the target and the conditions supporting it, rather than classifying the result as exact teacher-to-neural inheritance. Where a conventional teacher is also available, the neural guarantee can be compared with $\mathcal G_T$ independently of the mechanism by which it was obtained. That comparison establishes relative strength, but a separate argument is still required to claim that the guarantee was transferred from a teacher controller. This distinction allows a synthesis certificate and a teacher-based certificate to be evaluated within a common vocabulary without equating their logical provenance.

A further dimension is the stage at which assurances are constructed or checked. Architectural constraints and certified parameterizations may be specified before training, constraints may be imposed or maintained during optimization, and the final closed-loop system may be evaluated after training. Runtime supervision adds an assurance about the deployed composite system. These stages are not mutually exclusive and must not be mistaken for different levels of mathematical rigor. A pre-training formulation of sufficient conditions does not certify a particular network unless the final parameter values satisfy them. Likewise, a training-time projection supplies a guarantee only when its feasibility and enforcement assumptions are met. Post-training verification may independently confirm a property, identify a narrower certified domain or fail to produce a certificate because the selected condition is conservative. Multiple certificates can therefore be complementary without being logically redundant.

\begin{definitionbox}{Property-Inheritance Profile}
These distinctions are recorded in a property-specific \emph{inheritance profile}, used here also to characterize assurance claims that do not involve teacher-to-neural transfer:
\begin{equation}\label{eq:inheritance_profile}
\mathfrak H_{\mathcal P}(N)
=\bigl(\mathcal O_{\mathcal P},\mathcal M_{\mathcal P},
\mathcal G_N,\mathcal T_{\mathcal P},\mathcal E_{\mathcal P}\bigr).
\end{equation}
The origin $\mathcal O_{\mathcal P}$ identifies the teacher guarantee, when transfer is claimed, or the control-theoretic requirement assessed independently of a teacher. The mechanism $\mathcal M_{\mathcal P}$ specifies the verified transfer relation, synthesis conditions, independent verification or corrective intervention, as applicable. The guarantee $\mathcal G_N$ records the property and its scope; $\mathcal T_{\mathcal P}$ identifies when assurance is imposed or assessed, and $\mathcal E_{\mathcal P}$ records the evidence and its status. Teacher-based inheritance requires $\mathcal O_{\mathcal P}=\mathcal G_T$ together with a justified relation $\mathcal C_{T\rightarrow N}$, whereas property-constrained synthesis relies on the conditions of Eq.~\eqref{eq:inheritance_embedding}. Direct post-training certification may establish a separate claim without either mechanism. The same profile can also record a proposed guarantee whose verification remains unresolved.
\end{definitionbox}

Table~\ref{tab:inheritance_dimensions} summarizes the dimensions of a property-inheritance assessment and their correspondence with the profile defined in Eq.~\eqref{eq:inheritance_profile}. While origin, mechanism, stage and evidence correspond directly to individual components of the profile, strength and scope characterize the neural guarantee $\mathcal G_N$, with strength assessed relative to $\mathcal G_T$ whenever a teacher guarantee is available. These dimensions are logically distinct and do not form a hierarchy of assurance methods.

\begin{table}[t]
\centering
\caption{Dimensions of a property-inheritance assessment and their correspondence with Eq.~\eqref{eq:inheritance_profile}.}
\label{tab:inheritance_dimensions}
\small
\renewcommand{\arraystretch}{1.12}
\begin{tabular}{@{}p{0.28\linewidth}p{0.70\linewidth}@{}}
\hline
Dimension & Interpretation\\
\hline
Origin $\mathcal O_{\mathcal P}$ & Teacher-controller guarantee or control-theoretic design requirement.\\
Mechanism $\mathcal M_{\mathcal P}$ & Teacher transfer, constrained synthesis, independent verification or runtime enforcement.\\
Strength ($\mathcal G_N$) & Equivalent, weaker, stronger or incomparable specifications relative to $\mathcal G_T$, when available.\\
Scope ($\mathcal G_N$) & Initial-state domain, uncertainty class, time horizon and probabilistic assumptions.\\
Stage $\mathcal T_{\mathcal P}$ & Before training, during training, after training or at deployment.\\
Evidence $\mathcal E_{\mathcal P}$ & Analytical proof, sound computation, statistical assurance or empirical observation.\\
\hline
\end{tabular}
\end{table}

The profile avoids reducing assurance to a binary assertion or a universal inheritance score. It also separates the validity of a closed-loop property from the ability of a particular method to certify it. A failed feasibility test for a sufficient linear matrix inequality, for example, does not demonstrate that the neural network controller is unstable since it may expose conservatism in the chosen certificate class. Conversely, a favorable empirical assessment does not substantiate claims beyond the considered states and disturbances. The evidence component must therefore distinguish established satisfaction, incomplete verification and demonstrated violation. It should also record whether two certificates cover the same interconnection and compatible uncertainty descriptions before their conclusions are combined.

A neural network controller may therefore have several profiles, one for each property or distinct assurance claim. Their comparison preserves the provenance of each guarantee and the evidence supporting it, without attributing independently established properties to the teacher controller or conflating certificates for the original neural policy with those for a modified implementation.

\section{Conditions for Property Preservation}\label{sec:Preservation}

The property-specific guarantees defined in Section~\ref{sec:PropertyInheritance} require conditions that connect a neural feedback implementation to the behavior being claimed. This section examines those conditions for stability, robustness, performance and constraint satisfaction. Depending on the available information, a guarantee may follow from a verified relationship with a teacher closed-loop, from requirements imposed during neural synthesis or from an independent assessment of the trained controller. The emphasis here is on the mathematical implications and their validity domains, rather than on the training algorithms or numerical examples used to realize them.

\subsection{Stability Preservation}\label{subsec:stability_preservation}
Stability preservation can be addressed through different analytical approaches. A particular approach relies on retaining the teacher's Lyapunov function by bounding the effect of controller replacement on its decrease condition.
\begin{conditionbox}{Lyapunov Decrease}
Consider the disturbance-free closed-loop maps defined in Eq.~\eqref{eq:replacement_closedloop}. Suppose the teacher equilibrium is at the origin and the teacher admits a continuously differentiable, positive-definite Lyapunov function $V$ on a neighborhood $\mathcal D$. Let $\varphi_T$ be a positive-definite function such that
\begin{equation}\label{eq:pres_teacher_lyapunov}
V(F_T(x,0))-V(x)\leq-\varphi_T(\|x\|),\qquad x\in\mathcal D.
\end{equation}
The corresponding increment under the neural policy satisfies the exact identity
\begin{equation}\label{eq:pres_lyapunov_decomposition}
\begin{aligned}
V(F_N(x,0))-V(x)={}&V(F_T(x,0))-V(x)\\
&+V(F_N(x,0))-V(F_T(x,0)).
\end{aligned}
\end{equation}
If $V$ is Lipschitz continuous with constant $L_V$ on a set containing both successor states, the map discrepancy $d_F$ introduced in Eq.~\eqref{eq:replacement_map_error} gives
\begin{equation}\label{eq:pres_lyapunov_budget}
V(F_N(x,0))-V(x)\leq-\varphi_T(\|x\|)+L_V\|d_F(x,0)\|.
\end{equation}
Consequently, the verified condition
\begin{equation}\label{eq:pres_strict_decrease_condition}
L_V\|d_F(x,0)\|\leq\rho\,\varphi_T(\|x\|),\qquad 0\leq\rho<1,
\end{equation}
ensures strict Lyapunov decrease for nonzero states within its validity region. A stability conclusion also requires $F_N(0,0)=0$, appropriate comparison bounds for $V$ and a positively invariant sublevel set on which all the conditions hold. Under these assumptions, the teacher's Lyapunov function certifies local asymptotic stability of the neural closed-loop. Equation~\eqref{eq:pres_strict_decrease_condition} is sufficient rather than necessary; failure to preserve this particular function does not exclude stability under another certificate.
\end{conditionbox}

The influence of approximation error is especially transparent for a linear plant $x_{k+1}=Ax_k+Bu_k$. Let $\kappa_T(x)=K_Tx$, with $A_T=A+BK_T$ Schur stable. For prescribed $Q\succ0$, choose $P\succ0$ satisfying the discrete-time Lyapunov equation \cite{boyd-1994}:
\begin{equation}\label{eq:pres_linear_teacher_lyap}
A_T^{\mathsf T}PA_T-P=-Q.
\end{equation}
Writing $\pi_\theta(x)=K_Tx+\Delta_\theta(x)$, with $\Delta_\theta$ defined in Eq.~\eqref{eq:replacement_policy_error}, the neural dynamics become $x_{k+1}=A_Tx_k+B\Delta_\theta(x_k)$. The increment of $V(x)=x^{\mathsf T}Px$ is then
\begin{equation}\label{eq:pres_quadratic_difference}
\begin{aligned}
\Delta V_N(x)={}&-x^{\mathsf T}Qx
+2x^{\mathsf T}A_T^{\mathsf T}PB\Delta_\theta(x)\\
&+\Delta_\theta(x)^{\mathsf T}B^{\mathsf T}PB\Delta_\theta(x).
\end{aligned}
\end{equation}
Assume that the neural policy preserves the origin and that, on a neighborhood $\mathcal D$, a certified state-relative error bound holds,
\begin{equation}\label{eq:pres_relative_error}
\|\Delta_\theta(x)\|\leq\ell_\Delta\|x\|,\qquad x\in\mathcal D.
\end{equation}
Using Euclidean vector norms and their induced matrix norms yields
\begin{equation}\label{eq:pres_quadratic_bound}
\Delta V_N(x)\leq-\bigl(q-2a\ell_\Delta-b\ell_\Delta^2\bigr)\|x\|^2,
\end{equation}
where $q=\lambda_{\min}(Q)$, $a=\|A_T^{\mathsf T}PB\|$ and $b=\|B^{\mathsf T}PB\|$. Thus,
\begin{equation}\label{eq:pres_relative_stability_test}
2a\ell_\Delta+b\ell_\Delta^2<q
\end{equation}
is a sufficient exponential-stability condition on a positively invariant Lyapunov sublevel set contained in $\mathcal D$. It relates the decay available under the teacher to the local sensitivity of the approximation error. For dynamic feedback laws, the corresponding argument must use a suitable augmented closed-loop realization, as described in Section~\ref{subsec:reference_learned}.

\begin{figure}
\centering
\resizebox{\columnwidth}{!}{%
\begin{tikzpicture}[
    font=\sffamily\scriptsize,
    >=Latex,
    outer/.style={
        draw=black!55,
        fill=blue!5,
        line width=.65pt
    },
    inner/.style={
        draw=orange!85!black,
        fill=orange!13,
        line width=.7pt
    },
    arr/.style={
        -Latex,
        draw=black!65,
        line width=.65pt
    }
]


\draw[outer] (0,0) ellipse (1.53cm and 1.03cm);
\draw[inner] (0,0) ellipse (.49cm and .34cm);

\fill (0,0) circle (1pt);

\draw[arr] (-1.13,.13) -- (-.63,.08);
\draw[arr] (.95,-.52) -- (.55,-.31);
\draw[arr] (.46,.78) -- (.26,.44);

\node[anchor=east,text=black!70]
    at (-.51,-.26) {$\mathcal B_{r_\varepsilon}$};

\node[anchor=south west,text=black!70]
    at (-1.5,.8) {$\Omega_c$};

\node[align=center,text=black!70,anchor=south]
    at (0,1.23) {Decrease outside\\residual neighborhood};

\node[font=\sffamily\scriptsize\bfseries,anchor=north]
    at (0,-1.26) {Uniform Error Bound};

\node[anchor=north,text=black!75]
    at (0,-1.56) {$\|\Delta(x)\|\leq\varepsilon$};


\begin{scope}[xshift=4.15cm]

    \draw[outer] (0,0) ellipse (1.53cm and 1.03cm);

    \fill (0,0) circle (1.5pt);

    \draw[arr] (-1.2,.03) -- (-.59,.015);
    \draw[arr] (-.51,.67) -- (-.25,.32);
    \draw[arr] (.99,-.53) -- (.43,-.24);
    \draw[arr] (1.00,.47) -- (.42,.19);

    \node[anchor=west,text=black!70]
        at (.001,-.02) {$0$};

    \node[anchor=south west,text=black!70]
        at (-1.5,.8) {$\Omega_c$};

    \node[align=center,text=black!70,anchor=south]
        at (0,1.23) {Strict decrease toward\\the equilibrium};

    \node[font=\sffamily\scriptsize\bfseries,anchor=north]
        at (0,-1.26) {State-Relative Error Bound};

    \node[anchor=north,text=black!75]
        at (0,-1.56) {$\|\Delta(x)\|\leq\ell_\Delta\|x\|$};

\end{scope}

\end{tikzpicture}%
}
\caption{Schematic consequences of two approximation-error conditions. A uniform error bound can establish Lyapunov decrease outside a residual neighborhood, whereas a sufficiently small state-relative bound can preserve decrease toward the original equilibrium.}
\label{fig:pres_error_regimes}
\end{figure}
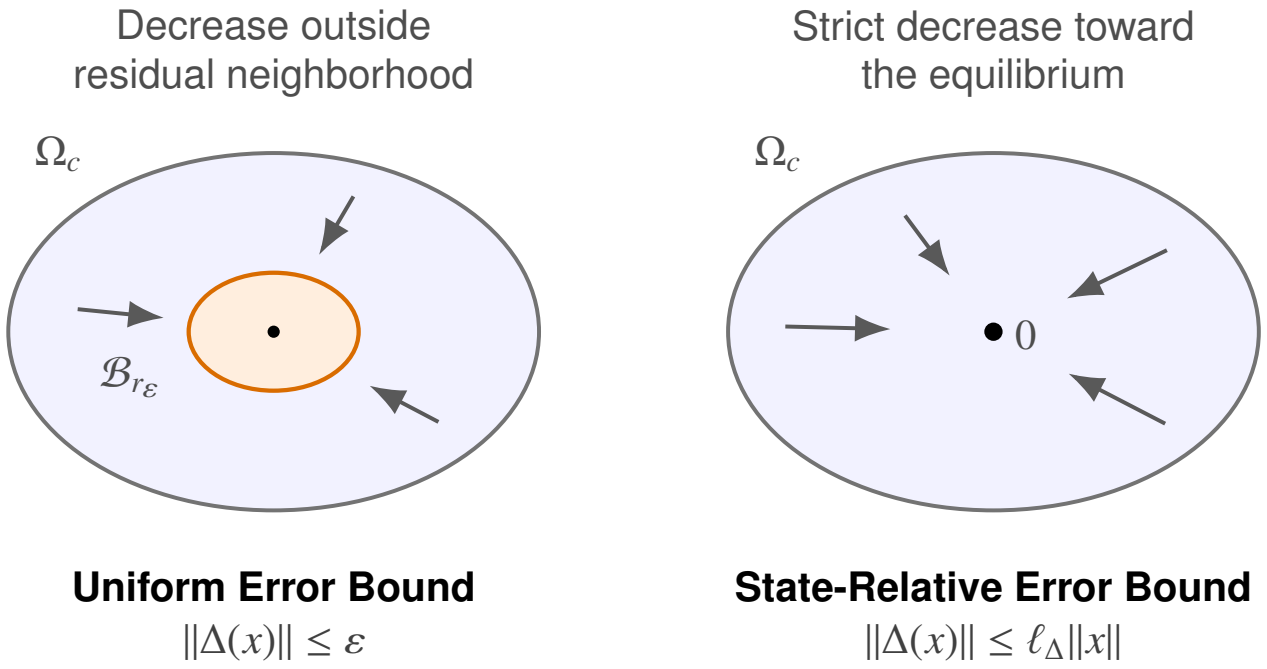

In contrast, suppose only a uniform error bound $\|\Delta_\theta(x)\|\leq\varepsilon$ is known over $\mathcal D$. Equation~\eqref{eq:pres_quadratic_difference} gives
\begin{equation}\label{eq:pres_uniform_lyap_bound}
\Delta V_N(x)\leq-q\|x\|^2+2a\varepsilon\|x\|+b\varepsilon^2.
\end{equation}
The right-hand side is strictly negative for $\|x\|>r_\varepsilon$, where
\begin{equation}\label{eq:pres_residual_radius}
r_\varepsilon=\frac{\varepsilon}{q}\left(a+\sqrt{a^2+qb}\right).
\end{equation}
With suitable invariance and boundedness assumptions, this decrease outside a residual region supports a practical-stability or ultimate-boundedness conclusion, but it does not by itself establish asymptotic convergence to the teacher equilibrium. Figure~\ref{fig:pres_error_regimes} depicts the two upper bounds on the Lyapunov increment. A uniform policy-error allowance allows a positive bound near the origin, whereas a sufficiently small state-relative error produces a negative quadratic bound away from it. The ReLU construction in Section~\ref{subsec:replacement_to_guarantees} demonstrates the corresponding distinction at the level of the closed-loop dynamics.

The same distinction underlies stability analysis for neural approximations of MPC. Fabiani and Goulart \cite{fabiani-2022} relate worst-case policy error to convergence toward a neighborhood and use local Lipschitz information to establish stronger convergence guarantees under additional assumptions. Their piecewise-affine formulation allows the relevant error quantities to be assessed through mixed-integer optimization. Earlier work on approximate receding-horizon control likewise relates implementation error to the stability margin available in the teacher design \cite{johansen-2003,canale-2008}. These results depend on explicit domains and verification conditions; neither a small training loss nor a uniform approximation bound suffices for asymptotic stability.

A distinct strategy verifies a Lyapunov condition for the neural closed-loop directly. If the teacher MPC optimal value function $V_T$ is a valid Lyapunov candidate under the required terminal and feasibility assumptions \cite{mayne-2000}, the learned policy may be assessed against
\begin{equation}\label{eq:pres_mpc_lyap_direct}
V_T\bigl(Ax+B\pi_\theta(x)\bigr)-V_T(x)\leq-\alpha_V(\|x\|)
\end{equation}
on a specified region, where $\alpha_V$ is positive definite. Equilibrium preservation, admissibility, invariance and the well-definedness of $V_T$ along the neural successor states remain necessary for the stated stability conclusion. Mixed-integer verification can exploit the piecewise-affine structure of the learned policy and the MPC value function to assess such inequalities regionally \cite{schwan-2023}. The resulting certificate depends on the verified optimization condition and domain, rather than on action-matching error alone.

Stability requirements can also be formulated independently of a teacher certificate. Local quadratic constraints and their integral-quadratic-constraint extensions allow stability analysis of neural feedback interconnections, including certain uncertain and delayed systems \cite{yin-2021}. Dynamic and acausal Zames-Falb multiplier constructions can reduce conservatism for suitable nonlinear interconnections \cite{pauli-2021b}. Related recurrent-equilibrium neural parameterizations impose stabilizing conditions during synthesis \cite{junnarkar-2022}. Such approaches establish a property of the specified neural interconnection when their conditions are satisfied; infeasibility of a sufficient test is not evidence that the implemented controller will result in an unstable control system.

\subsection{Robustness Preservation}\label{subsec:robustness_preservation}

A robustness claim specifies both a closed-loop property and the perturbations against which that property is required to hold. Writing $\mathfrak U$ for an admissible family of uncertainties affecting the plant model or the feedback interconnection, such as parametric variations, unmodeled dynamics, gain variations, frequency-domain disk uncertainties or communication delays, a generic robust-stability statement is
\begin{equation}\label{eq:pres_robust_statement}
\Sigma_N(\Delta)\text{ is internally stable},\qquad \forall\Delta\in\mathfrak U.
\end{equation}
Here $\Delta$ denotes an uncertainty realization or operator, not the neural policy discrepancy $\Delta_\theta$. The family $\mathfrak U$ must specify whether the perturbations are constant, time varying or dynamic; external disturbances $w_k$ retain the meaning introduced in Section~\ref{subsec:reference_learned}. This distinction is necessary when comparing nominal stability, robust stability and induced input-output performance. For example, consider a discrete-time polytopic plant
\begin{equation}\label{eq:pres_polytopic_plant}
\begin{aligned}
x_{k+1}&=A(\lambda_k)x_k+B(\lambda_k)u_k,\\
A(\lambda)&=\sum_{i=1}^{s}\lambda_i A_i,\qquad
B(\lambda)=\sum_{i=1}^{s}\lambda_i B_i,
\end{aligned}
\end{equation}
where $\lambda_k\in\Lambda=\{\lambda\in\mathbb R_{\geq0}^{s}:\sum_{i=1}^{s}\lambda_i=1\}$. For fixed linear feedback $u=Kx$, a common $P\succ0$ satisfying
\begin{equation}\label{eq:pres_polytope_lmi}
(A_i+B_iK)^{\mathsf T}P(A_i+B_iK)-P\prec0,
\quad i=1,\ldots,s,
\end{equation}
certifies quadratic stability throughout the uncertainty polytope, including arbitrary switching among admissible convex combinations \cite{boyd-1994}. Neural policies generally introduce state dependence and possibly affine offsets, so applying the same vertex test to a single fixed gain does not establish stability for the complete learned law. Region-dependent affine descriptions require the appropriate offsets and transitions to be addressed. Alternatively, a verified discrepancy from a robust teacher policy can be incorporated into a disturbance or Lyapunov budget. For polytopic systems, approximation-based conditions of this type have been used to establish ultimate boundedness and related closed-loop properties under specified error levels \cite{fabiani-2024}.

A different robustness requirement concerns a stability margin for a prescribed feedback perturbation. Let $\mathfrak D(\alpha,\sigma)$ represent a disk uncertainty family with radius parameter $\alpha$ and skew $\sigma$, under a fixed loop-breaking and normalization convention. The corresponding requirement is
\begin{equation}\label{eq:pres_disk_property}
\Sigma_N(\Delta)\text{ is internally stable},\qquad
\forall\Delta\in\mathfrak D(\alpha,\sigma).
\end{equation}
Disk margins characterize simultaneous gain and phase variations for the specified interconnection \cite{seiler-2020}. Their numerical values are meaningful only relative to the selected perturbation location, uncertainty interpretation and model representation. In particular, a disk-margin certificate for a frozen local-affine realization cannot be extended to the full nonlinear neural network controller without further analysis.

Quadratic constraints offer one route to such robustness analysis. Consider the uncertain discrete-time interconnection
\begin{equation}\label{eq:pres_iqc_interconnection}
\begin{aligned}
x_{k+1}&=A_cx_k+B_cv_k,\\
z_k&=C_cx_k+D_cv_k,\\
v_k&=\Delta(z_k).
\end{aligned}
\end{equation}
Suppose the interconnection is well posed and the uncertainty satisfies the pointwise hard quadratic constraint
\[
\begin{bmatrix}z_k\\v_k\end{bmatrix}^{\mathsf T}
M\begin{bmatrix}z_k\\v_k\end{bmatrix}\geq0
\]
for all admissible signal pairs, where $M=M^{\mathsf T}$ is a valid multiplier. With $V(x)=x^{\mathsf T}Px$ and $P\succ0$, a sufficient dissipation condition is
\begin{equation}\label{eq:pres_iqc_lmi}
\begin{aligned}
&\begin{bmatrix}
A_c^{\mathsf T}PA_c-P&A_c^{\mathsf T}PB_c\\
B_c^{\mathsf T}PA_c&B_c^{\mathsf T}PB_c
\end{bmatrix}
+E^{\mathsf T}ME\prec0,\\
&E=\begin{bmatrix}C_c&D_c\\0&I\end{bmatrix}.
\end{aligned}
\end{equation}
Indeed, the left-hand matrix evaluated on $[x_k^{\mathsf T}\;v_k^{\mathsf T}]^{\mathsf T}$ equals the storage increment plus the nonnegative quadratic constraint term. Under the stated assumptions, the strict inequality therefore enforces storage decrease. This pointwise condition is an illustrative special case of quadratic-constraint analysis; disk-margin tests require the corresponding loop transformation and uncertainty multiplier, and dynamic IQCs require attention to their factorization and finite-horizon boundary terms \cite{megretski-1997,seiler-2014}. Continuous-time implementations use a storage derivative in place of the discrete-time increment and have different associated matrix inequalities.

Properties related to robustness can also shape neural synthesis, but the location of the imposed condition matters. Pauli et al. use semidefinite methods to constrain the Lipschitz behavior of neural networks during training \cite{pauli-2021}. This yields a network-level sensitivity bound that can support a subsequent closed-loop argument, but it does not by itself certify the stability of an arbitrary plant-controller interconnection. Junnarkar et al. instead couple adversarial training of a neural network controller and storage function with post-training formal verification of robust dissipativity, providing a closed-loop guarantee when the specified inequalities are verified \cite{junnarkar-2026b}. Both exploit control-relevant constraints in learning, while their certified objects and verification stages differ. Robust-control-based stability analysis of neural MPC approximations supplies a further teacher-aware mechanism when plant uncertainty and an appropriate baseline certificate are available \cite{nguyen-2021}. These mechanisms should be distinguished by the properties actually verified, not grouped solely because semidefinite or adversarial optimization appears in their training procedures.

\subsection{Performance Guarantees}\label{subsec:performance_preservation}
Performance preservation requires quantifying the effect of controller replacement on a specified closed-loop objective. A particular approach consists of deriving finite-horizon cost bounds from verified policy approximation errors.
\begin{boundbox}{Finite-Horizon Performance}
Stability of a neural closed-loop does not determine its regulation cost, tracking accuracy or disturbance attenuation. Performance guarantees therefore require a specified objective, horizon and class of admissible initial states and disturbances. For a common stage cost $\ell(x,u)$ and terminal cost $V_f(x)$, define the finite-horizon costs of the teacher and neural policies as
\begin{equation}\label{eq:pres_cost_functional}
J_j^H(x_0,\mathbf w)=\sum_{k=0}^{H-1}\ell(x_k^j,u_k^j)+V_f(x_H^j),
\quad j\in\{T,N\},
\end{equation}
where both trajectories begin at $x_0$ and are driven by the same disturbance sequence $\mathbf w=(w_0,\ldots,w_{H-1})$. Assume they remain in a common domain where the teacher closed-loop map is contractive with factor $0\leq\lambda<1$, uniformly over admissible disturbances. If the plant is Lipschitz in the input with constant $L_{f,u}$ and the neural policy satisfies $\|\Delta_\theta(x)\|\leq\varepsilon$, the trajectory estimate in Eq.~\eqref{eq:replacement_trajectory_bound} gives
\begin{equation}\label{eq:pres_traj_performance_bound}
\|x_k^N-x_k^T\|\leq\delta_k,\qquad
\delta_k=\frac{L_{f,u}\varepsilon(1-\lambda^k)}{1-\lambda}.
\end{equation}
Suppose, in addition, that the teacher policy is Lipschitz with constant $L_\kappa$, the stage cost is separately Lipschitz in state and input with constants $L_{\ell,x}$ and $L_{\ell,u}$, and the terminal cost is Lipschitz with constant $L_{V_f}$. Since the control actions are evaluated along different trajectories,
\begin{equation}\label{eq:pres_control_performance_bound}
\|u_k^N-u_k^T\|\leq\varepsilon+L_\kappa\delta_k.
\end{equation}
Combining the state and control estimates yields
{\small
\begin{equation}\label{eq:pres_finite_horizon_cost_bound}
\begin{aligned}
|J_N^H-J_T^H|\leq{}&\sum_{k=0}^{H-1}\Bigl[(L_{\ell,x}
+L_{\ell,u}L_\kappa)\delta_k+L_{\ell,u}\varepsilon\Bigr]+L_{V_f}\delta_H.
\end{aligned}
\end{equation}
}
The resulting bound scales with the approximation error for a fixed horizon, subject to the assumed contractivity and regularity conditions. It does not follow from a small empirical imitation loss, and it need not remain informative over an undiscounted infinite horizon. Incremental stability allows more general trajectory comparisons, at the cost of additional hypotheses and comparison functions \cite{angeli-2002}. Thus, a verified action-error estimate becomes a performance guarantee only after the effect of that error on closed-loop trajectories and costs has been controlled.
\end{boundbox}

For MPC approximations, the controller's optimization structure can provide further information about action errors or value-function changes. Optimization-based bounds on the discrepancy between neural and MPC policies quantify an important intermediate object, but a closed-loop cost claim still requires an appropriate propagation or objective-sensitivity argument \cite{drummond-2022}. The distinction is also relevant to tracking requirements, which may concern the asymptotic offset rather than a finite-horizon accumulated cost. Offset-free setpoint tracking with neural feedback has been examined through explicit stability and equilibrium considerations \cite{pauli-2020}. Consequently, the performance criterion should be stated before interpreting the effect of an approximate or corrected policy.

An independently specified input-output performance requirement can instead be expressed through dissipativity. With disturbance signal $w_k$, regulated output $z_k$ and nonnegative storage function $S$, suppose the neural closed-loop system satisfies
\begin{equation}\label{eq:pres_dissipation}
S(x_{k+1})-S(x_k)\leq\gamma^2\|w_k\|^2-\|z_k\|^2.
\end{equation}
Summation from $k=0$ to $H-1$ gives
\begin{equation}\label{eq:pres_induced_gain}
\sum_{k=0}^{H-1}\|z_k\|^2\leq
\gamma^2\sum_{k=0}^{H-1}\|w_k\|^2+S(x_0).
\end{equation}
For zero initial storage and suitable well-posedness and signal assumptions, this is an induced-$\ell_2$ gain guarantee. It concerns the declared disturbance-to-output mapping, not necessarily a teacher-specific cost or imitation objective. The underlying storage-function perspective follows dissipativity theory \cite{willems-1972}. Synthesis under closed-loop dissipativity conditions, including neural network controllers trained through semidefinite projection, illustrates how such guarantees can be imposed without transferring a teacher's performance certificate \cite{junnarkar-2026}. Their interpretation nonetheless depends on the chosen supply rate, plant model and uncertainty class.

\subsection{Safety and Constraint Satisfaction}\label{subsec:safety_preservation}

Safety and admissibility require the state and applied input to remain within prescribed sets under the claimed initial conditions and disturbances. Let $\mathcal C\subseteq\mathcal X_{\mathrm{safe}}$ be a candidate robustly invariant set and $\mathcal U$ the admissible input set. For the uncertain plant in Eq.~\eqref{eq:replacement_plant}, the conditions
\begin{equation}\label{eq:pres_safety_invariance}
\begin{aligned}
f(x,\pi_\theta(x),w)&\in\mathcal C,\\
\pi_\theta(x)&\in\mathcal U,
\end{aligned}\qquad
\forall(x,w)\in\mathcal C\times\mathcal W,
\end{equation}
ensure state and input admissibility for all subsequent time steps whenever $x_0\in\mathcal C$ and the closed-loop is well defined. This condition establishes robust forward invariance, which is distinct from empirical evidence obtained through finite-horizon simulations and from the feasibility of a particular predictive optimization problem \cite{blanchini-1999}.

\begin{conditionbox}{Constraint Preservation}
Teacher-based safety transfer may exploit unused margins in the teacher's state and input constraints. Consider an input-affine plant $f(x,u,w)=f_0(x,w)+Bu$, with constant $B$, and let $\mathbb B_\varepsilon=\{d\in\mathbb R^m:\|d\|\leq\varepsilon\}$. If the teacher is defined on $\mathcal C$, the bound $\|\Delta_\theta(x)\|\leq\varepsilon$ holds there, and
\begin{equation}\label{eq:pres_safety_erosion}
\begin{aligned}
F_T(x,w)+B\mathbb B_\varepsilon&\subseteq\mathcal C,\\
\kappa_T(x)+\mathbb B_\varepsilon&\subseteq\mathcal U,
\end{aligned}\quad
\forall(x,w)\in\mathcal C\times\mathcal W,
\end{equation}
then the neural policy satisfies Eq.~\eqref{eq:pres_safety_invariance}. The inclusions express a geometric margin around the teacher's successor state and control action. For convex constraint sets, they can be expressed using tightened constraints or the Pontryagin difference. Such margins may exist only on an inner invariant subset of the teacher's feasible region. A certified action-error bound is therefore sufficient for admissibility only when combined with information about the teacher dynamics and the distance to the relevant constraint boundaries.
\end{conditionbox}

Recursive feasibility imposes a further requirement on the evolution of a predictive controller. Let $\mathcal X_{\mathrm{feas}}$ denote the states for which the associated optimization problem admits a feasible solution. A sufficient invariance-based requirement is that the implemented closed-loop system maps the considered feasible operating set into itself for every admissible uncertainty realization, while respecting the applied input constraints. Standard MPC results use terminal sets and terminal control laws to construct such arguments, while robust MPC additionally exploits disturbance-invariant sets and constraint tightening \cite{mayne-2000,mayne-2004}. Approximation errors must be accommodated explicitly to retain those implications. This can be done through error-tolerant robust MPC formulations \cite{hertneck-2018} or by modifying the applied action through a feasible correction or supervisory mechanism \cite{paulson-2020,hose-2025}. In the latter case, the guarantee concerns the modified closed-loop controller, not the raw neural map.

An alternative sufficient condition can be expressed with a barrier-type function. If $\mathcal C=\{x:h(x)\geq0\}$, and $0\leq\eta_h\leq1$, then
\begin{equation}\label{eq:pres_barrier_condition}
h\bigl(f(x,\pi_\theta(x),w)\bigr)
\geq(1-\eta_h)h(x),\quad
\forall(x,w)\in\mathcal C\times\mathcal W,
\end{equation}
implies that successors of states in $\mathcal C$ remain in $\mathcal C$. Enforcing the inequality only at training samples does not certify it throughout the stated domain. Design approaches that embed invariance requirements into the learned control law offer one way to address this issue \cite{markolf-2025}. At deployment, a safety filter may instead select an action from the robust one-step admissible set \cite{wabersich-2021}:
\begin{equation}\label{eq:pres_safe_filter}
\mathcal U_{\mathrm{safe}}(x)
=\{u\in\mathcal U:f(x,u,w)\in\mathcal C,\ \forall w\in\mathcal W\}.
\end{equation}
Provided this set is nonempty on the operating region and the selected action is applied to the plant, the resulting interconnection satisfies the one-step invariance condition. Its performance must be assessed with the intervention mechanism included.

Finally, a trained neural closed-loop may be verified directly using sound overapproximations of its reachable states and applied inputs. Inclusion of these enclosures within the admissible sets establishes constraint satisfaction for the specified initial set, uncertainty class and horizon. Reachability methods for neural feedback illustrate this approach \cite{everett-2021}. Conservative enclosures can leave a safe controller uncertified, while an observed violation is a counterexample to the corresponding universal claim. The distinction is between what a verification procedure has established and what the actual closed-loop satisfies on the stated domain.

\section{Certification Approaches: Illustrative Examples}\label{sec:Certification}

\begin{figure*}[t]
\centering
\resizebox{\textwidth}{!}{%
\begin{tikzpicture}[
    font=\sffamily\small,
    >=Latex,
    node distance=7mm,
    block/.style={
        draw=black!65,
        rounded corners=2pt,
        minimum width=2.45cm,
        minimum height=1.0cm,
        text width=2.15cm,
        inner sep=3pt,
        align=center,
        fill=black!2
    },
    result/.style={
        draw=black!65,
        rounded corners=2pt,
        minimum width=2.75cm,
        minimum height=1.0cm,
        text width=2.45cm,
        inner sep=3pt,
        align=center,
        fill=black!6
    },
    arrow/.style={
        ->,
        thick,
        black!75
    },
    dashedarrow/.style={
        ->,
        thick,
        densely dashed,
        black!65
    },
    lab/.style={
        font=\sffamily\scriptsize,
        black!75
    }
]


\node[block] (p1) at (2.7,4.2)
    {Benchmark System};

\node[block,right=of p1] (p2)
    {PID Teacher};

\node[block,right=of p2] (p3)
    {Imitation Learning};

\node[block,right=of p3] (p4)
    {Robustness\\Certification};

\node[result,right=of p4] (p5)
    {Robustness\\Assessment};

\node[
    font=\sffamily\bfseries\small,
    anchor=east
] at ($(p1.west)+(-4mm,0)$)
    {PID-to-NN};

\draw[arrow] (p1.east) -- (p2.west);
\draw[arrow] (p2.east) -- (p3.west);
\draw[arrow] (p3.east) -- (p4.west);
\draw[arrow] (p4.east) -- (p5.west);

\node[block,below=10mm of p3] (p3b)
    {Constrained\\Training};

\node[block] (p4b) at (p4 |- p3b)
    {IQC/LMI\\Verification};

\draw[dashedarrow]
    (p1.south) |- (p3b.west);

\draw[dashedarrow]
    (p3b.east) -- (p4b.west);

\draw[dashedarrow]
    (p4b.east) -| (p5.south);


\node[block] (m1) at (2.7,0)
    {Benchmark System};

\node[block] (m2) at (p2 |- m1)
    {MPC Teacher};

\node[block] (m3) at (p3 |- m1)
    {Neural Policy\\Approximation};

\node[block] (m4) at (p4 |- m1)
    {Closed-Loop\\Verification};

\node[result] (m5) at (p5 |- m1)
    {Stability \& Constraints Assessment};

\node[
    font=\sffamily\bfseries\small,
    anchor=east
] at ($(m1.west)+(-4mm,0)$)
    {MPC-to-NN};

\draw[arrow] (m1.east) -- (m2.west);
\draw[arrow] (m2.east) -- (m3.west);
\draw[arrow] (m3.east) -- (m4.west);
\draw[arrow] (m4.east) -- (m5.west);

\node[block,below=10mm of m3] (m3b)
    {Approximation\\Error Bounds};

\draw[dashedarrow]
    (m3.south) -- (m3b.north);

\draw[dashedarrow]
    (m3b.east) -| (m5.south);

\end{tikzpicture}%
}
\caption{Certification workflows for the PID-to-NN robustness and MPC-to-NN stability and constraint examples. Solid arrows indicate the primary controller-replacement procedures, while dashed arrows represent synthesis and certification approaches.}
\label{fig:benchmark_overview}
\end{figure*}
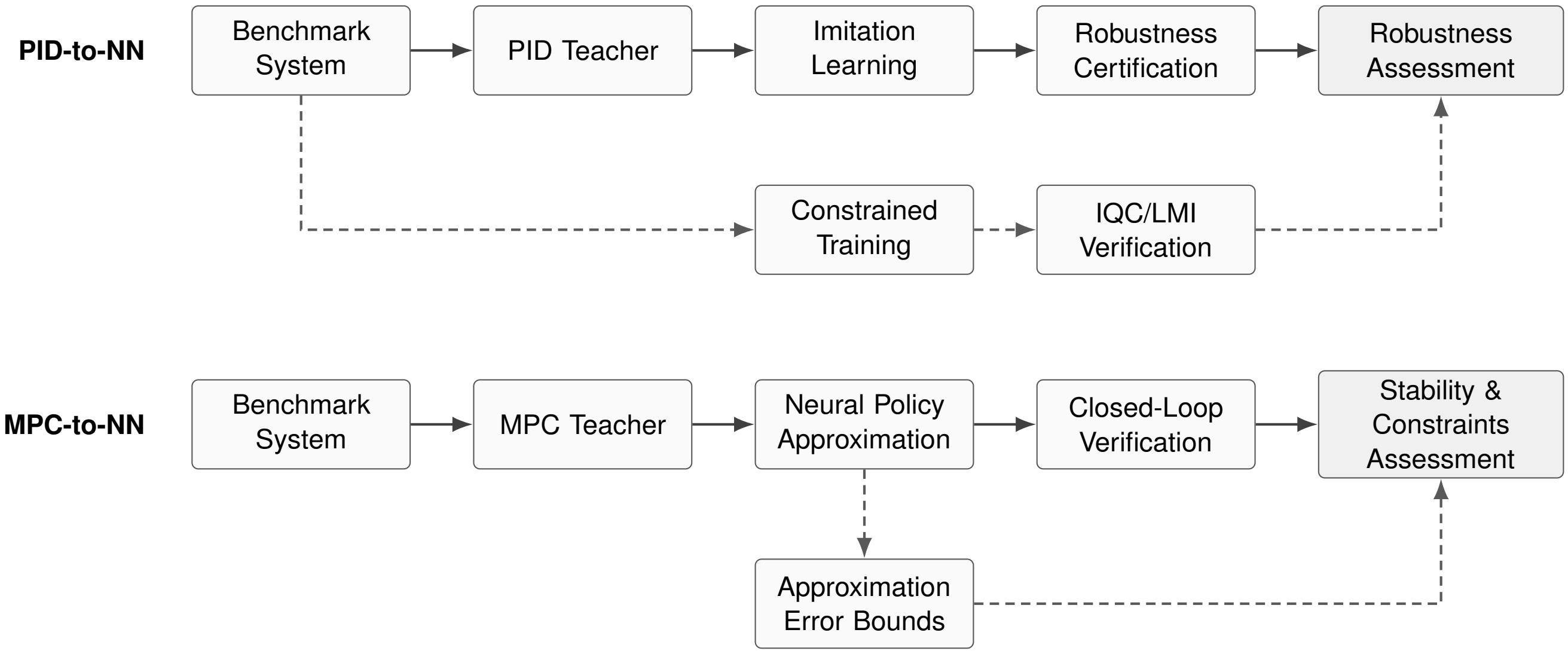

The preservation conditions discussed in Section~\ref{sec:Preservation} can support different claims depending on the neural policy, the teacher design and the evidence available for the implemented feedback system. This section considers two controlled settings. The first examines disk-margin requirements for neural network controllers synthesized under robustness constraints and for feedforward policies learned from a PID teacher. The second evaluates stability, equilibrium preservation and input admissibility for a neural approximation of constrained MPC. Figure~\ref{fig:benchmark_overview} locates the synthesis and post-training analyses within these examples.

\subsection{PID-to-NN: Robustness Certification}\label{subsec:certification_pid}

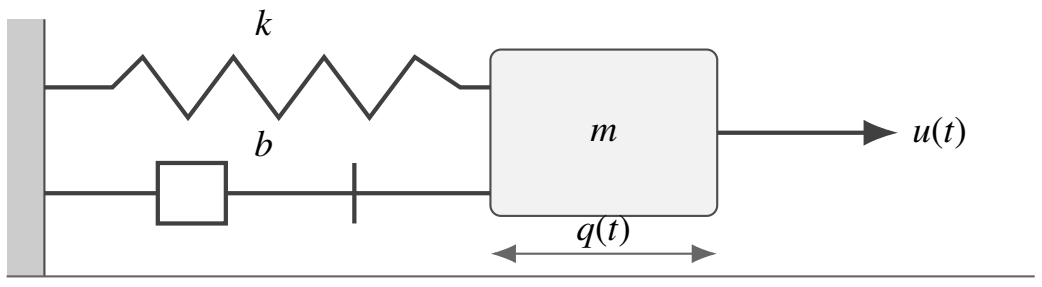
\begin{figure}
\centering
\begin{tikzpicture}[
  x=1cm,y=1cm,
  font=\sffamily\scriptsize,
  >=Latex,
  force/.style={->,thick,black!75},
  dim/.style={black!55,thin},
  every node/.style={inner sep=1pt}
]

\fill[black!20] (0,0.3) rectangle (0.25,2.0);
\draw[black!70] (0.25,0.3) -- (0.25,2.0);

\draw[black!60] (0,0.3) -- (6.8,0.3);

\draw[rounded corners=2pt,fill=black!5,draw=black!70] (3.2,0.7) rectangle (4.7,1.8);
\node at (3.95,1.25) {$m$};

\draw[black!75,thick]
(0.25,1.55) -- (0.7,1.55)
-- (0.9,1.75) -- (1.2,1.35) -- (1.5,1.75) -- (1.8,1.35)
-- (2.1,1.75) -- (2.4,1.35) -- (2.7,1.75) -- (3.0,1.55)
-- (3.2,1.55);
\node[anchor=south] at (1.7,1.85) {$k$};

\draw[black!75,thick] (0.25,0.85) -- (1.0,0.85);
\draw[black!75,thick] (1.0,0.65) rectangle (1.45,1.05);
\draw[black!75,thick] (1.45,0.85) -- (2.3,0.85);
\draw[black!75,thick] (2.3,0.65) -- (2.3,1.05);
\draw[black!75,thick] (2.3,0.85) -- (3.2,0.85);
\node[anchor=south] at (1.7,1.05) {$b$};

\draw[force] (4.7,1.25) -- (5.9,1.25);
\node[anchor=west] at (5.95,1.25) {$u(t)$};

\draw[<->,black!60] (3.2,0.45) -- (4.7,0.45);
\node[anchor=south] at (3.95,0.45) {$q(t)$};

\end{tikzpicture}
\caption{Mass-spring-damper benchmark used for the PID-to-NN robustness example.}
\label{fig:mass_spring_damper}
\end{figure}

The physical benchmark is the mass-spring-damper system in Fig.~\ref{fig:mass_spring_damper}.  Its displacement $q(t)$ and applied force $u(t)$ satisfy
\begin{equation}\label{eq:pid_benchmark_plant}
m\ddot q(t)+b\dot q(t)+kq(t)=u(t).
\end{equation}
With $m=1$, $b=0.8$ and $k=1$, the transfer function is
\begin{equation}\label{eq:pid_benchmark_transfer}
G(s)=\frac{1}{s^2+0.8s+1}.
\end{equation}
The conventional controller is a parallel-form PID controller with a filtered derivative,
\begin{equation}\label{eq:pid_benchmark_teacher}
\begin{aligned}
C_T(s)&=K_p+\frac{K_i}{s}+\frac{K_d s}{\tau_f s+1},\\
(K_p,K_i,K_d,\tau_f)&=(2,0.7,0.45,0.15).
\end{aligned}
\end{equation}
The PID has different roles in the two studies. In constrained synthesis, it is a nominal comparison rather than an imitation target. In the second study, it generates training targets and supplies the teacher robustness margin. Both studies use the same physical plant, but their neural architectures, learning objectives and certification domains differ.

\subsubsection{Robustness-Constrained Synthesis}\label{subsubsec:pid_training_time}

We adapt the disk-margin-constrained synthesis approach of Junnarkar et al.~\cite{junnarkar-2025} to the mass-spring-damper benchmark, using a modified version of the publicly available implementation.\footnote{Original implementation: \url{https://github.com/neelayjunnarkar/nn-stability-margins}; adapted here to the mass-spring-damper benchmark.} The method alternates policy optimization with semidefinite projection of a recurrent implicit neural network controller. Integral quadratic constraints (IQCs) describe the neural nonlinearities and the prescribed plant-input uncertainty, yielding sufficient linear matrix inequality (LMI) conditions for the desired robustness margin. The balanced disk radius $\alpha=0.35$ is imposed as a design requirement, with input saturation excluded from the modeled interconnection. This radius is a certification target rather than a computed maximum margin or a margin inherited from the PID.

\begin{figure*}
\centering
\includegraphics[width=0.80\textwidth]{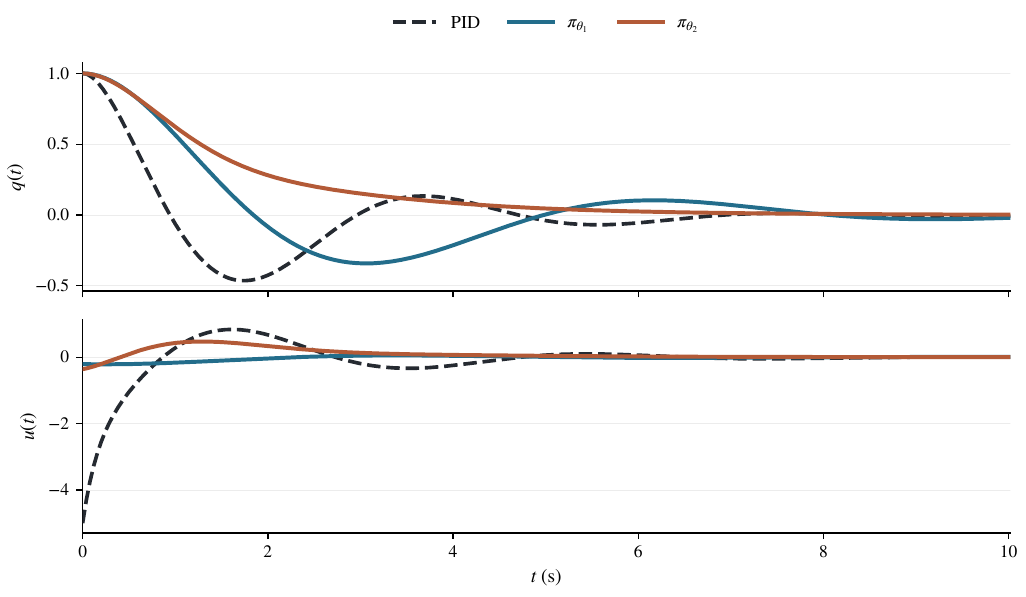}
\caption{Nominal closed-loop responses of the mass-spring-damper system under PID control and robustness-constrained neural network controllers from $x(0)=[1\;\;0]^\top$.}\label{fig:pid_nn_closed_loop}
\end{figure*}

Two policies, $\pi_{\theta_1}$ and $\pi_{\theta_2}$, are trained with the same recurrent implicit architecture, initial random seed and training configuration, but for $40\,960$ and $200\,704$ environment steps, respectively. Each controller has eight implicit nonlinear units, with proximal policy optimization (PPO) interleaved with semidefinite projection. The different training budgets allow a comparison of nominal behavior under a fixed robustness requirement. Figure~\ref{fig:pid_nn_closed_loop} shows the displacement and control responses from the plant initial condition $x(0)=[1\;\;0]^\top$. Over the simulated interval, both neural network controllers regulate displacement with smaller initial control actions than the PID; $\pi_{\theta_1}$ exhibits a more pronounced displacement excursion than $\pi_{\theta_2}$. Since imitation of the PID is not their training objective, trajectory agreement is not an appropriate certification criterion for these policies.

For a post-training check of the prescribed disk-margin condition, the controller parameters are frozen and the semidefinite feasibility problems are resolved with MOSEK.\footnote{\url{https://www.mosek.com/}} The implementation checks positive definiteness of the certificate variables $P$ and $\Lambda$, a strict well-posedness inequality represented by $W$, and the main IQC/LMI residual $\mathcal M$. In compact form, the numerical tests are
\begin{equation}\label{eq:pid_nn_certificate_conditions}
\begin{aligned}
P&\succeq\varepsilon I,\qquad \Lambda\succeq\varepsilon I,\\
W&\preceq-\varepsilon I,\qquad \mathcal M\preceq0,
\end{aligned}
\end{equation}
where $\varepsilon=10^{-3}$ is the prescribed definiteness margin. The matrices $W$ and $\mathcal M$ follow the well-posedness and IQC formulations of the adopted synthesis method; these summary conditions do not replace the full interconnection-dependent LMIs. Table~\ref{tab:pid_nn_certificate} gives the frozen-weight spectral diagnostics. Both optimizations returned an optimal solver status and satisfied the sufficient inequalities within numerical tolerances. 

\begin{table*}
\centering
\caption{Frozen-weight IQC/LMI certification diagnostics for the two recurrent neural network controllers. Both policies were trained with a prescribed disk radius of $\alpha=0.35$ and subsequently verified by solving the associated semidefinite problems with MOSEK.}
\label{tab:pid_nn_certificate}
\small
\setlength{\tabcolsep}{4pt}
\begin{tabular}{@{}lcccccc@{}}
\toprule
Controller & Training steps & $\lambda_{\min}(P)$ & $\lambda_{\min}(\Lambda)$ & $\lambda_{\max}(W)$ & $\lambda_{\max}(\mathcal{M})$ & SDP status \\
\midrule
$\pi_{\theta_1}$ & $40\,960$ & $1.25\times10^{-3}$ & $2.07\times10^{-3}$ & $-1.00\times10^{-3}$ & $5.11\times10^{-10}$ & Optimal \\
$\pi_{\theta_2}$ & $200\,704$ & $1.00\times10^{-3}$ & $9.01\times10^{-3}$ & $-1.45\times10^{-3}$ & $3.86\times10^{-11}$ & Optimal \\
\bottomrule
\end{tabular}
\end{table*}

Thus, the reported evidence supports numerical feasibility of the prescribed $\alpha=0.35$ disk-margin condition for the frozen controllers under the adopted IQC model. 

\subsubsection{Certification After Imitation Learning}\label{subsubsec:pid_madrigal_certification}

The second study follows the post-training local-affine robustness analysis of Madrigal et al.~\cite{madrigal-2026}.\footnote{Original implementation: \url{https://github.com/sebastian-mb-UAB/LocalInheritedDMCertification4NNControl}; the benchmark and two-network comparison are adapted here.} The plant is sampled under a zero-order hold, and the PID in Eq.~\eqref{eq:pid_benchmark_teacher} is discretized by the Tustin transformation with $T_s=0.02\,\mathrm{s}$. Its sampled-data response supplies the imitation labels. The neural policy uses the dynamic regressor
\begin{equation}\label{eq:pid_madrigal_regressor}
\xi_k=
\begin{bmatrix}
e_k^{\mathrm{tr}}&e_{k-1}^{\mathrm{tr}}&\cdots&e_{k-9}^{\mathrm{tr}}&i_{e,k}&u_{k-1}
\end{bmatrix}^{\!\top},
\end{equation}
where $e_k^{\mathrm{tr}}=-q_k$ is the tracking error for zero-reference regulation and $i_{e,k}=i_{e,k-1}+T_s e_k^{\mathrm{tr}}$ is updated before evaluating the current action. The superscript distinguishes the tracking error from the teacher--neural state separation $e_k$ in Section~\ref{subsec:replacement_errors}. Each controller is a $12$-$64$-$32$-$16$-$1$ feedforward network with LeakyReLU hidden units (negative slope $0.01$) and a linear output. Although its map is feedforward in $\xi_k$, the implemented controller is dynamic because the regressor contains delayed and integral states, consistent with the augmented-state formulation of Section~\ref{subsec:reference_learned}.

Two independently initialized networks are learned from PID data. Batch learning (BL) uses teacher-generated trajectories, whereas enhanced scheduled sampling (ESS) \cite{comas-2025,comas-2026}, progressively includes states reached by a mixed teacher-neural policy. The mixed input is
\begin{equation}\label{eq:pid_madrigal_scheduled_sampling}
u_k^{\mathrm{mix}}=(1-p_k)u_{T,k}+p_k\pi_\theta(\xi_k),\qquad 0\leq p_k\leq1,
\end{equation}
with $p_k$ increased during training while the PID action remains the imitation target. Both procedures use additional near-equilibrium examples and terms favoring local imitation and equilibrium consistency. Candidate checkpoints are screened for nominal Schur stability of the locally linearized augmented closed-loop before the independent robustness assessment. This selection step should be distinguished from the disk-margin certificate itself.

After training, the network weights and input standardization are frozen. Writing $f_\theta$ for the uncentered neural map, the deployed controller is defined by $\pi_\theta(\xi)=f_\theta(\xi)-f_\theta(0)$, ensuring $\pi_\theta(0)=0$ in the ideal arithmetic model. Away from activation boundaries, the LeakyReLU policy has an exact linear representation on the activation cell containing $\xi^\star=0$, namely
\begin{equation}\label{eq:pid_madrigal_local_gain}
\begin{aligned}
\pi_\theta(\xi)&=K_{\xi,0}\xi,\\
K_{\xi,0}&=W_4D_3W_3D_2W_2D_1W_1\Pi^{-1},
\end{aligned}
\end{equation}
where $W_\ell$ are the trained weight matrices, $D_\ell$ contain the local activation slopes and $\Pi$ is the diagonal input-standardization matrix. The regressor dynamics must be included when forming the corresponding finite-dimensional linear controller $K_{N,0}(z)$ and discrete-time closed-loop realization; $K_{\xi,0}$ is not by itself a static feedback gain from the physical plant state.

Nominal internal stability of each frozen augmented realization is checked using $\rho(A_{\mathrm{cl}})<1$. Under the shared balanced disk-margin convention, the local transfer channel and its computed radius are
\begin{equation}\label{eq:pid_madrigal_local_disk}
G_{\mathrm{DM},0}(z)=\frac{S_0(z)-T_0(z)}{2},\qquad
\alpha_{\mathrm{LA}}=\|G_{\mathrm{DM},0}\|_\infty^{-1}.
\end{equation}
The functions $S_0$ and $T_0$ are the sensitivity and complementary sensitivity of the relevant frozen linear feedback interconnection. Since the PID and the neural local realizations use the same plant and uncertainty convention, the ratio
\begin{equation}\label{eq:pid_madrigal_retention}
\eta_{\mathrm{LA}}=\frac{\alpha_{\mathrm{LA}}}{\alpha_T}
\end{equation}
quantifies the retained \emph{local-affine} margin relative to the PID teacher radius $\alpha_T$. It does not measure inheritance of a nonlinear global margin.

To test selected radii independently of training, let $(A_d,B_d,C_d,D_d)$ be a discrete-time realization of $G_{\mathrm{DM},0}$ and set $\gamma=\alpha_{\mathrm{cert}}^{-1}$. A sufficient discrete-time bounded-real condition is the existence of $X\succ0$ satisfying
\begin{equation}\label{eq:pid_madrigal_bounded_real}
\mathcal H_{\mathrm{BR}}(X,\gamma)=
\begin{bmatrix}
\Phi&A_d^{\mathsf T}XB_d&C_d^{\mathsf T}\\
*&\Psi&D_d^{\mathsf T}\\
*&*&-I
\end{bmatrix}\prec0,
\end{equation}
where $\Phi=A_d^{\mathsf T}XA_d-X$, $\Psi=B_d^{\mathsf T}XB_d-\gamma^2I$ and asterisks denote symmetric blocks. Under the standard realization and internal-stability assumptions, exact strict feasibility gives $\|G_{\mathrm{DM},0}\|_\infty<\gamma$. The numerical results below instead establish solver-tolerance feasibility for the frozen local models. In this assessment, only $X$ is optimized; the network parameters remain fixed.

\begin{figure*}[t]
\centering
\includegraphics[width=0.80\textwidth]{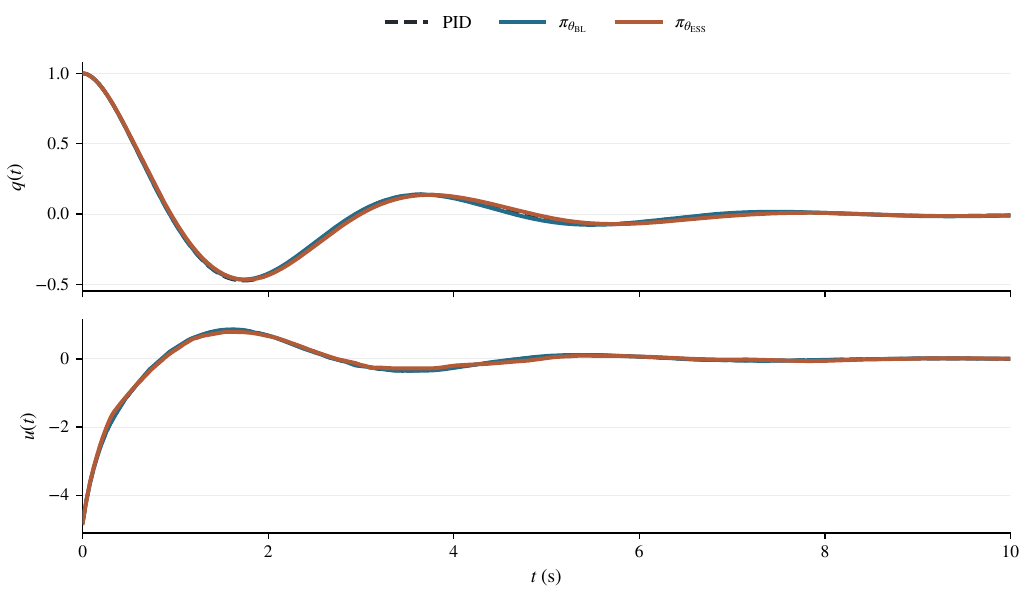}
\caption{Nominal closed-loop responses of the mass-spring-damper system under PID control and the BL and ESS neural network controllers trained through imitation learning.}\label{fig:madrigal_pid_nn_closed_loop}
\end{figure*}

Figure~\ref{fig:madrigal_pid_nn_closed_loop} compares the nominal responses of the PID, the two deployed nonlinear neural controller based policies under the same physical initial condition. The neural responses reproduce the principal PID transient features for this test, but their robustness margins differ. Table~\ref{tab:madrigal_local_disk} reports nominal Schur stability, computed local disk radii and representative bounded-real SDP checks. The teacher PID has $\alpha_T=0.770196$, whereas BL and ESS yield $\alpha_{\mathrm{LA}}=0.4126$ and $0.7409$, respectively, corresponding to $\eta_{\mathrm{LA}}=0.536$ and $0.962$. The SDP tests are feasible within solver tolerances at radii $0.40$ for BL and $0.70$ for ESS; a common radius of $0.35$ was also checked for both networks.

\begin{table*}[t]
\centering
\small
\setlength{\tabcolsep}{3pt}
\caption{Frozen local-affine disk-margin assessment of imitation-learned controllers. The teacher margin is $\alpha_T=0.770196$, and $\eta_{\mathrm{LA}}=\alpha_{\mathrm{LA}}/\alpha_T$.}\label{tab:madrigal_local_disk}
\begin{tabular}{@{}lccccccc@{}}
\toprule
Controller & $\rho(A_{\mathrm{cl}})$ & $\alpha_{\mathrm{LA}}$ & $\eta_{\mathrm{LA}}$ & $\alpha_{\mathrm{cert}}$ & $\lambda_{\min}(X)$ & $\lambda_{\max}(\mathcal H_{\mathrm{BR}}(X,\gamma))$ & SDP status \\
\midrule
$\pi_{\theta_{\mathrm{BL}}}$ & 0.9969 & 0.4126 & 0.536 & 0.40 & $3.497\times10^{-8}$ & $-9.253\times10^{-9}$ & Optimal \\
$\pi_{\theta_{\mathrm{ESS}}}$ & 0.9912 & 0.7409 & 0.962 & 0.70 & $3.396\times10^{-8}$ & $-4.561\times10^{-9}$ & Optimal \\
\bottomrule
\end{tabular}
\end{table*}

The evidence concerns local linear realizations within the corresponding activation cells. It supports neither a domain-wide nonlinear disk-margin claim nor a direct numerical ranking against the training-time IQC certificate, whose controller class and uncertainty model differ. However, within the shared PID imitation setting, the different BL and ESS radii quantify a meaningful difference in the local robustness retained by the learned policies.

\subsection{MPC-to-NN: Stability and Constraints}\label{subsec:certification_mpc}

The second benchmark considers a constrained MPC law approximated by a feedforward ReLU network. It uses the double-integrator example and pretrained policy distributed with the EVANQP implementation of Schwan et al.~\cite{schwan-2023}.\footnote{Original EVANQP implementation: \url{https://github.com/PREDICT-EPFL/evanqp}. The offset correction and the local activation-region analyses reported here are additional assessments.} The purpose is to examine different properties of the \emph{same} learned controller, including the consequences of a simple post-training modification, rather than to compare alternative network training budgets.

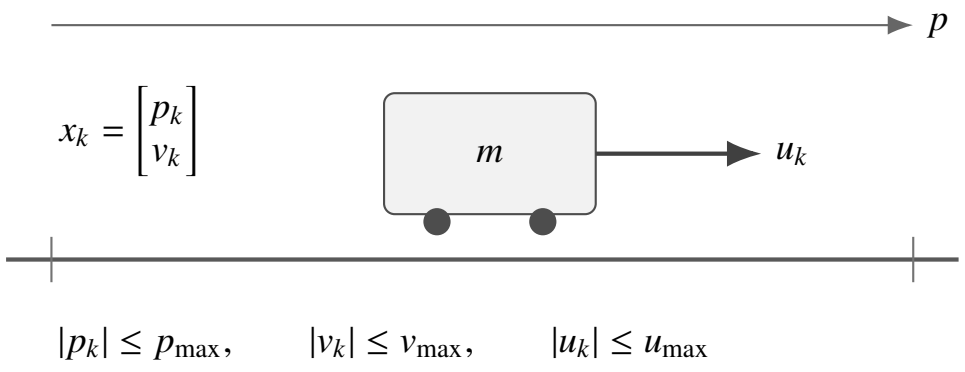
\begin{figure}
\centering
\begin{tikzpicture}[
  x=1cm,y=1cm,
  font=\sffamily\scriptsize,
  >=Latex,
  force/.style={->,thick,black!75},
  every node/.style={inner sep=1pt}
]
\draw[black!65,thick] (0.5,0.6) -- (6.8,0.6);
\draw[black!55] (0.8,0.45) -- (0.8,0.75);
\draw[black!55] (6.5,0.45) -- (6.5,0.75);
\draw[rounded corners=2pt,fill=black!5,draw=black!70] (3.0,0.9) rectangle (4.4,1.7);
\fill[black!70] (3.35,0.85) circle (0.09);
\fill[black!70] (4.05,0.85) circle (0.09);
\node at (3.7,1.3) {$m$};
\draw[force] (4.4,1.3) -- (5.5,1.3);
\node[anchor=west] at (5.55,1.3) {$u_k$};
\draw[->,black!60] (0.8,2.15) -- (6.5,2.15);
\node[anchor=west] at (6.55,2.15) {$p$};
\node[align=left,anchor=west] at (0.8,1.45)
{$x_k=\begin{bmatrix}p_k\\ v_k\end{bmatrix}$};
\node[align=left,anchor=west] at (0.8,0.05)
{$|p_k|\leq p_{\max},\qquad |v_k|\leq v_{\max},\qquad |u_k|\leq u_{\max}$};
\end{tikzpicture}
\caption{Constrained double-integrator benchmark used to examine stability and constraint inheritance in MPC-to-NN controller replacement.}
\label{fig:double_integrator_physical}
\end{figure}

The plant is the frictionless cart shown in Fig.~\ref{fig:double_integrator_physical}, with state $x_k=[p_k\;\;v_k]^\top$ and normalized acceleration input $u_k$. Its unit-step forward-Euler model is
\begin{equation}\label{eq:mpc_nn_plant}
\begin{aligned}
x_{k+1}&=Ax_k+Bu_k,\\
A&=\begin{bmatrix}1&1\\0&1\end{bmatrix},\qquad
B=\begin{bmatrix}0\\1\end{bmatrix}.
\end{aligned}
\end{equation}
The MPC teacher $\kappa_T$ has prediction horizon $N=10$, weights $Q=I$ and $R=0.1$, a discrete-time Riccati terminal penalty and a terminal invariant-set constraint. The prescribed bounds are $|p_k|\leq10$, $|v_k|\leq10$ and $|u_k|\leq1$. Teacher stability and recursive feasibility depend on the feasible initial-state set, terminal conditions and exact-model assumptions of the standard MPC construction \cite{mayne-2000}.

\begin{figure*}
\centering
\includegraphics[width=0.85\textwidth]{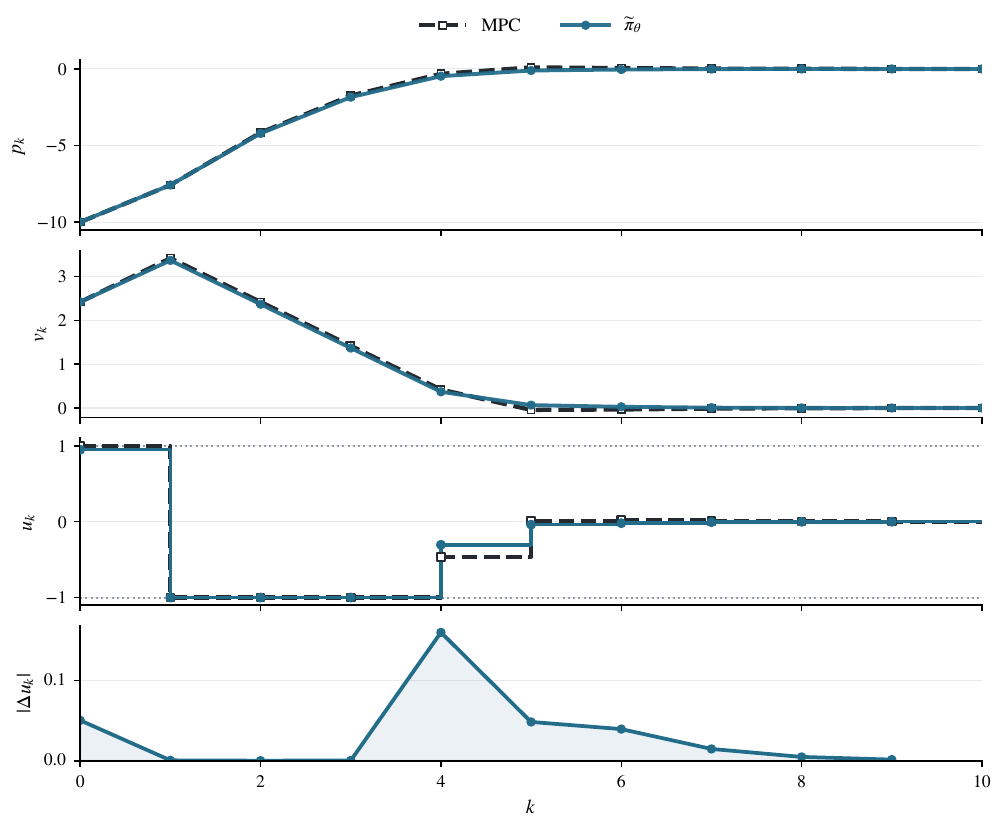}
\caption{Nominal closed-loop responses of the constrained double integrator under the teacher MPC and the offset-corrected neural policy $\widetilde{\pi}_\theta$, from $x_0=[-10\;\;2.42015]^\top$. The panels show position, velocity, input and the absolute difference between the inputs applied along the respective closed-loop trajectories.}
\label{fig:mpc_nn_closed_loop}
\end{figure*}

\begin{examplebox}{Equilibrium Recovery}
The learned first-action policy $\pi_\theta:\mathbb R^2\to\mathbb R$ has three ReLU hidden layers with $25$ units each. Besides the original pretrained policy, we consider the offset-corrected implementation
\begin{equation}\label{eq:mpc_nn_offset_correction}
\widetilde\pi_\theta(x)=\pi_\theta(x)-\pi_\theta(0).
\end{equation}
This adjustment enforces $\widetilde\pi_\theta(0)=0$ without changing the state-dependent slopes within an activation cell. It provides a controlled test of equilibrium recovery, not a general constraint-enforcement mechanism.
\end{examplebox}
\newpage
Figure~\ref{fig:mpc_nn_closed_loop} compares the MPC and corrected neural feedback from $x_0=[-10\;\;2.42015]^\top$ over ten sampling steps. Position and velocity responses are close along this trajectory, while the input traces show a more visible discrepancy. The plotted input difference compares actions along the \emph{respective} closed-loop trajectories and is therefore distinct from the same-state policy error defined in Eq.~\eqref{eq:replacement_policy_error}. The initial condition lies outside the local Lyapunov regions constructed below; the simulation should accordingly be read as nominal behavior rather than as a certificate on that initial state.

\begin{figure*}[t]
\centering
\includegraphics[width=0.80\textwidth]{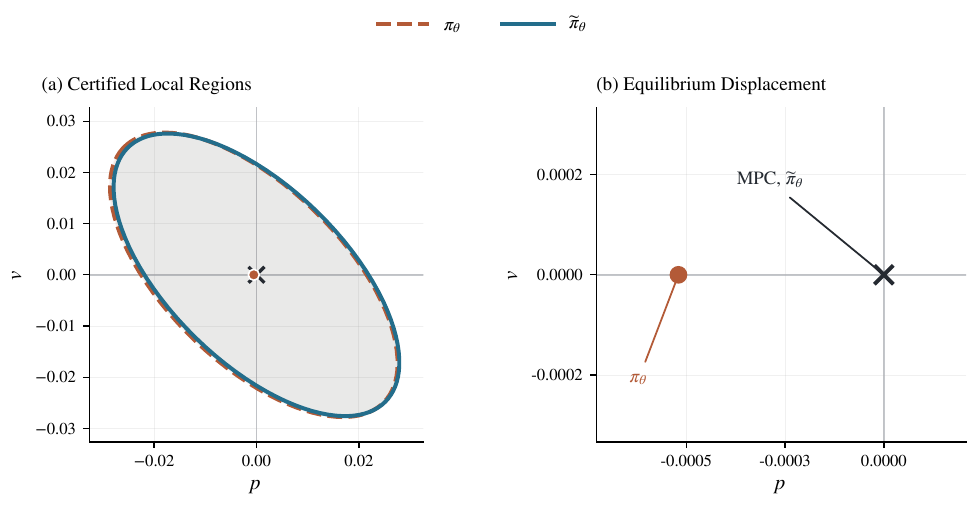}
\caption{Local stability certificates for the neural network policies. (a) Quadratic Lyapunov sublevel sets contained in their respective ReLU activation regions and admissible state/input sets. (b) Magnified view of the equilibrium displacement.}
\label{fig:mpc_nn_local_stability}
\end{figure*}

\begin{figure*}[t]
\centering
\includegraphics[width=0.85\textwidth]{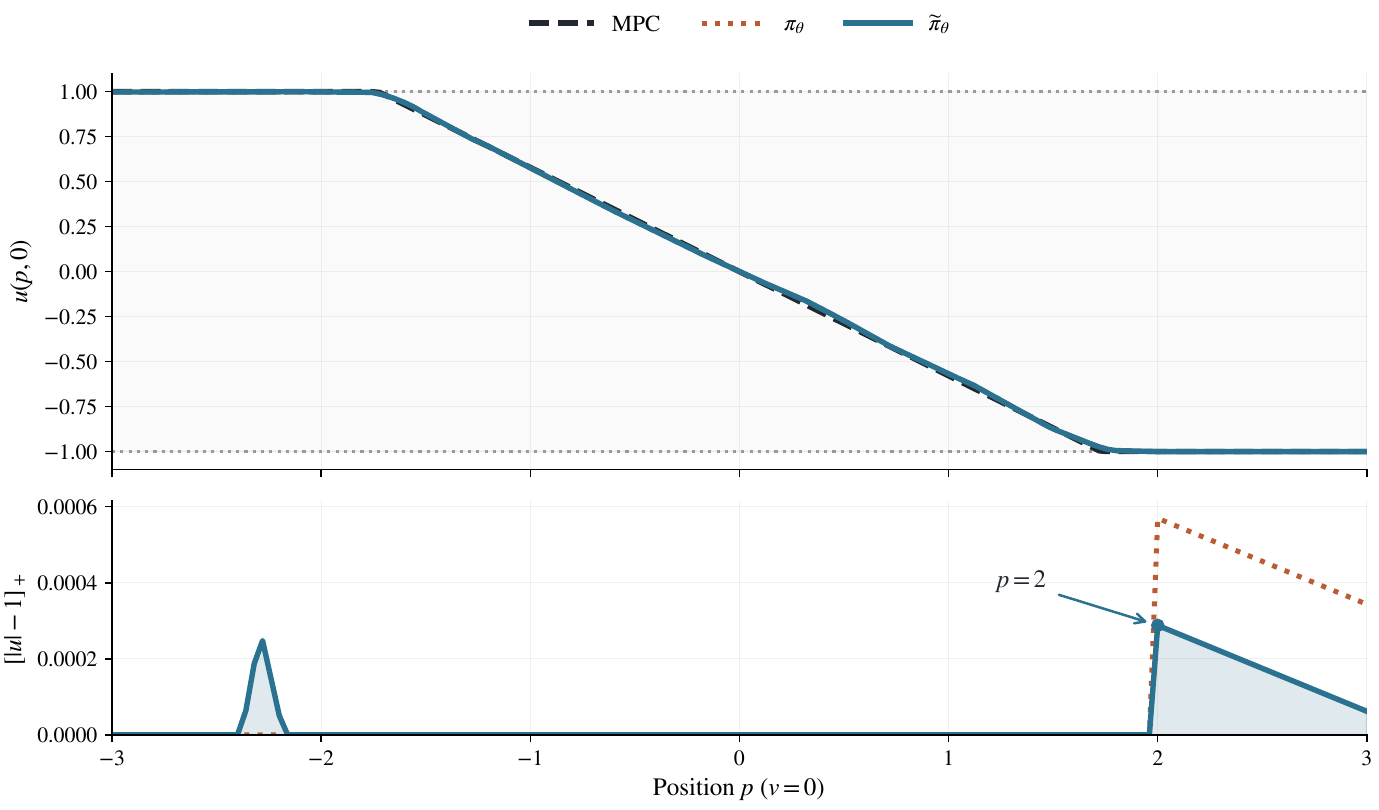}
\caption{Input-constraint assessment along $v=0$ for the teacher MPC, the original neural policy $\pi_\theta$ and the offset-corrected policy $\widetilde{\pi}_\theta$. The lower panel reports $[|u|-1]_+=\max\{0,|u|-1\}$, highlighting that equilibrium recovery does not guarantee input admissibility outside the locally verified region.}
\label{fig:mpc_nn_input_constraints}
\end{figure*}

To assess the approximation on a common state domain, let $\mathcal X_{\mathrm{feas}}$ denote the set of feasible initial states of the teacher MPC and $\mathcal X_{\mathrm{ver}}$ the search set encoded in the mixed-integer comparison. The relevant domain is $\mathcal D=\mathcal X_{\mathrm{feas}}\cap\mathcal X_{\mathrm{ver}}$, which does not necessarily coincide with the entire state-constraint set. Following the mixed-integer formulation of \cite{schwan-2023}, the same-state discrepancy is
\begin{equation}\label{eq:mpc_nn_worst_case_error}
\varepsilon_{\mathcal D}=\sup_{x\in\mathcal D}
|\pi_\theta(x)-\kappa_T(x)|.
\end{equation}
The mixed-integer computation gives a reported numerical value of approximately $5.0766\times10^{-2}$ for the original policy. Its status as a uniform \emph{upper bound} requires confirmation of the encoded search domain, the solver's global bound and the final optimality gap. We retain this distinction because a feasible mixed-integer incumbent alone does not establish the supremum. For any validated upper bound $\overline\varepsilon_{\mathcal D}$ on the original discrepancy, the correction satisfies
\begin{equation}\label{eq:mpc_nn_corrected_error_bound}
\begin{aligned}
|\widetilde\pi_\theta(x)-\kappa_T(x)|
&\leq|\pi_\theta(x)-\kappa_T(x)|+|\pi_\theta(0)|,\\
\overline\varepsilon_{\mathcal D}^{\,\mathrm{corr}}
&=\overline\varepsilon_{\mathcal D}+|\pi_\theta(0)|,
\end{aligned}
\end{equation}
where the second line defines a conservative upper bound, conditional on the validity of $\overline\varepsilon_{\mathcal D}$. Substituting the reported original value gives approximately $5.1048\times10^{-2}$. This is an algebraic comparison, not the outcome of a second global mixed-integer optimization.

The consequences for the closed-loop equilibrium can be examined directly. At the MPC equilibrium, evaluation gives $\pi_\theta(0)=-2.8156\times10^{-4}$. Thus $F_N(0)=B\pi_\theta(0)\neq0$. With the teacher MPC optimal value function $V_T=J_{\mathrm{MPC}}^\star$, the measured increment at the origin is
\begin{equation}\label{eq:mpc_nn_value_counterexample}
V_T\bigl(F_N(0)\bigr)-V_T(0)
=2.2840\times10^{-7}>0.
\end{equation}
The original neural network controller therefore fails to retain both the teacher equilibrium and the decrease of the teacher MPC value function at the origin. Neither result decides the stability of the neural feedback about another equilibrium.

In a fixed ReLU activation cell, $\pi_\theta(x)=K_\sigma x+c_\sigma$. Solving the affine fixed-point equation yields a nearby equilibrium $x_\theta^\star\approx[-5.2\times10^{-4}\;\;0]^\top$. The corresponding local gain $K_\sigma=[-0.54137\;\;-1.44867]$ gives $A_\sigma=A+BK_\sigma$, with $\rho(A_\sigma)=0.304476$. A quadratic Lyapunov matrix $P_\sigma\succ0$ is obtained from
\begin{equation}\label{eq:mpc_nn_local_lyapunov}
\begin{aligned}
A_\sigma^{\mathsf T}P_\sigma A_\sigma-P_\sigma&=-I,\\
P_\sigma&\approx
\begin{bmatrix}2.63478&1.65280\\1.65280&2.69397\end{bmatrix}\succ0.
\end{aligned}
\end{equation}
For both equilibria, activation-cell and admissibility checks yield the sublevel sets
\begin{equation}\label{eq:mpc_nn_ellipsoids}
\begin{aligned}
\mathcal E_\theta
&=\bigl\{x:(x-x_\theta^\star)^\top P_\sigma(x-x_\theta^\star)\leq1.2793\times10^{-3}\bigr\},\\
\mathcal E_c
&=\bigl\{x:x^\top P_\sigma x\leq1.2626\times10^{-3}\bigr\}.
\end{aligned}
\end{equation}
The original and corrected equilibria lie in the same activation cell, so the local state-feedback gain and Lyapunov matrix are unchanged by the offset correction. Within each applicable ellipsoid, the local affine dynamics satisfy $W(e_{k+1})-W(e_k)=-\|e_k\|^2$, with $e=x-x_\theta^\star$ for the original policy and $e=x$ for the corrected policy. Together with the inclusion checks, this establishes positive invariance, local asymptotic stability and admissibility on the indicated sets for the idealized closed-loop models. Figure~\ref{fig:mpc_nn_local_stability} shows both certified regions and the small displacement of the original neural equilibrium.

The preceding Lyapunov guarantees are local. Figure~\ref{fig:mpc_nn_input_constraints} compares the MPC, original neural policy and offset-corrected policy on the state slice $v=0$. At $x=[2\;\;0]^\top$, the two neural actions are $-1.000570$ and approximately $-1.000288$, respectively, violating the input limit $u\geq-1$ by $5.70\times10^{-4}$ and $2.88\times10^{-4}$. The state is outside both certified ellipsoids, so this observation does not contradict their local admissibility results. It does show that correcting the equilibrium does not enforce the original input limits globally. At a saturated teacher action, the outward constraint margin is zero; extending admissibility requires a suitable margin-and-error argument such as Eq.~\eqref{eq:pres_safety_erosion}, or an explicit projection or safety filter acting on the deployed control input.

Table~\ref{tab:mpc_nn_inheritance} summarizes the results for the MPC, uncorrected neural network controller and corrected implementation. The assessment reveals equilibrium recovery, independently certified regional stability, unresolved domain-wide stability and demonstrated constraint violation. These outcomes emphasize the property-dependent nature of assurance, since neither offset correction nor local Lyapunov certification ensures preservation of all MPC guarantees.
\begin{table*}[t]
\centering
\caption{Property-specific assessment of the MPC replacement. The teacher stability guarantee is conditional on the feasible set and MPC design assumptions; the neural local certificates refer to the indicated invariant ellipsoids.}
\label{tab:mpc_nn_inheritance}
\small
\setlength{\tabcolsep}{4pt}
\renewcommand{\arraystretch}{1.12}
\begin{tabular}{@{}p{0.48\textwidth}ccc@{}}
\toprule
Property & MPC & $\pi_\theta$ & $\widetilde{\pi}_\theta$ \\
\midrule
Equilibrium near the origin & $[0,\,0]^\top$ & $[-5.2\times10^{-4},\,0]^\top$ & $[0,\,0]^\top$ \\
Origin preserved as equilibrium & Yes & No & Yes \\
Local closed-loop spectral radius & --- & $0.304476$ & $0.304476$ \\
Certified local Lyapunov level $\gamma$ & --- & $1.2793\times10^{-3}$ & $1.2626\times10^{-3}$ \\
MPC value-function increment at $x=0$ & $0$ & $+2.2840\times10^{-7}$ & $0$ \\
Input violation at $x=[2,\,0]^\top$ & $0$ & $5.70\times10^{-4}$ & $2.88\times10^{-4}$ \\
Numerical policy-discrepancy estimate on $\mathcal D$ & $0$ & $0.05077$ & $\leq0.05105$ \\
Stability guarantee & MPC feasible set\textsuperscript{\dag} & Locally on $\mathcal E_\theta$ & Locally on $\mathcal E_c$ \\
\bottomrule
\end{tabular}
\par\vspace{3pt}
{\footnotesize \textsuperscript{\dag}Under the nominal model, recursive-feasibility and terminal-design assumptions.}
\end{table*}

\subsection{Inheritance Profile Assessment}\label{subsec:certification_profile}

Table~\ref{tab:certification_profiles} applies the profile of Eq.~\eqref{eq:inheritance_profile} to the preceding cases. Each entry identifies the relevant origin, assurance mechanism, stage, established scope and evidence, without imposing a ranking across different control properties.

The PID examples distinguish a robustness requirement embedded at the synthesis stage from a post-training assessment of locally affine, imitation-learned controllers. In the MPC example, equilibrium recovery, local stability and admissibility are established through different tests and on different domains. The profile makes these differences explicit while preserving the distinction between teacher-based inheritance, independently established guarantees and corrected implementations.

\begin{table*}
\centering
\caption{Application of the property-specific inheritance profile from Eq.~\eqref{eq:inheritance_profile}. Entries identify the provenance, mechanism, stage, actual scope, and evidence for each property.}
\label{tab:certification_profiles}
\scriptsize
\setlength{\tabcolsep}{2.5pt}
\renewcommand{\arraystretch}{1.20}
\begin{tabular}{@{}>{\raggedright\arraybackslash}p{0.125\textwidth}>{\raggedright\arraybackslash}p{0.137\textwidth}>{\raggedright\arraybackslash}p{0.188\textwidth}>{\raggedright\arraybackslash}p{0.100\textwidth}>{\raggedright\arraybackslash}p{0.185\textwidth}>{\raggedright\arraybackslash}p{0.175\textwidth}@{}}
\toprule
Case / Property & Origin $\mathcal O_{\mathcal P}$ & Mechanism $\mathcal M_{\mathcal P}$ & Stage $\mathcal T_{\mathcal P}$ & Guarantee $\mathcal G_N$ & Evidence $\mathcal E_{\mathcal P}$ \\
\midrule
\cite{schwan-2023}/Equilibrium & MPC equilibrium at the origin & Direct closed-loop evaluation and output-offset correction & Post-training & Lost for $\pi_\theta$; recovered for $\widetilde{\pi}_\theta$ & Nonzero $\pi_\theta(0)$ and exact centering identity \\
\cite{schwan-2023}/Stability & MPC stability as teacher context & Independent ReLU-affine Lyapunov analysis & Post-training & Local asymptotic stability on $\mathcal E_\theta$ and $\mathcal E_c$ & Lyapunov equation and ellipsoid inclusion checks \\
\cite{schwan-2023}/Constraints & MPC state and input limits & Invariant-set checks and direct policy evaluation & Post-training & Admissible within certified sets; input violation at a tested state & Set inclusions and a counterexample at $[2,0]^\top$ \\
\cite{junnarkar-2025}/Disk-Margin & Prescribed robustness requirement & IQC/LMI-constrained neural synthesis & Training and verification & Target disk radius $\alpha=0.35$ under the method's assumptions & Frozen-weight SDP feasibility within tolerances \\
\cite{madrigal-2026}/Disk-Margin & PID margin as comparison baseline & Independent bounded-real verification of frozen local-affine models & Post-training & Local margins $0.4126$ (BL) and $0.7409$ (ESS) & Schur tests, computed margins, and SDP feasibility \\
\bottomrule
\end{tabular}
\end{table*}
\section{Quantifying Property Degradation}\label{sec:Degradation}

\begin{discussionbox}
\reviewboxheading{Discussion}{Degradation versus Conservatism}
The preservation conditions and certification procedures examined above do not, by themselves, determine how much a closed-loop property changes when a controller is replaced. Three comparisons must be distinguished. The first concerns the properties of the teacher and neural closed-loop systems under a matched specification. The second concerns the guarantees that can be established for each system, whose strength also depends on the certification procedure. The third concerns behavior observed under selected initial conditions and uncertainties. Agreement in one comparison does not necessarily imply agreement in the others. In particular, a weaker certificate may reflect analytical conservatism rather than inferior closed-loop behavior, whereas a valid counterexample can disprove a claimed universal property.
\end{discussionbox}

\begin{figure*}
\centering
\resizebox{0.97\textwidth}{!}{%
\begin{tikzpicture}[
    font=\sffamily\small,>=Latex,
    source/.style={draw=black!70,fill=black!5,rounded corners=2pt,minimum width=5.35cm,minimum height=0.88cm,align=center},
    layer/.style={draw=black!65,rounded corners=2pt,text width=5.12cm,minimum height=1.17cm,align=center,inner sep=4pt,fill=white},
    compare/.style={font=\sffamily\scriptsize,align=center,text width=3.25cm,fill=white,inner sep=2pt},
    note/.style={draw=black!55,fill=black!4,rounded corners=2pt,align=center,text width=14.75cm,minimum height=0.73cm,inner sep=4pt},
    arrow/.style={->,line width=0.85pt,black!70},
    support/.style={->,densely dashed,line width=0.75pt,black!60}
]
\node[note] (spec) at (0,4.90) {\textbf{Matched Comparison Specification}\\[-1pt]\scriptsize Common Property, Model, Domain, Disturbance Class, Horizon and Quantitative Criterion};
\node[source] (t) at (-5.35,3.62) {\textbf{Teacher Closed-Loop}\quad $\Sigma_T$};
\node[source] (n) at (5.35,3.62) {\textbf{Neural Closed-Loop}\quad $\Sigma_N$};
\node[layer] (ta) at (-5.35,1.95) {\textbf{Underlying Property}\\\scriptsize Stability, Robustness, Cost\\or Admissibility};
\node[layer] (na) at (5.35,1.95) {\textbf{Underlying Property}\\\scriptsize Stability, Robustness, Cost\\or Admissibility};
\node[layer] (tc) at (-5.35,0.04) {\textbf{Certified Statement}\\\scriptsize Verified Requirement or Bound\\on an Explicit Validity Domain};
\node[layer] (nc) at (5.35,0.04) {\textbf{Certified Statement}\\\scriptsize Verified Requirement or Bound\\on an Explicit Validity Domain};
\node[layer] (to) at (-5.35,-1.87) {\textbf{Observed Behavior}\\\scriptsize Sampled Trajectories, Costs and Tested Uncertainties};
\node[layer] (no) at (5.35,-1.87) {\textbf{Observed Behavior}\\\scriptsize Sampled Trajectories, Costs and Tested Uncertainties};
\draw[arrow] (t.south)--(ta.north);
\draw[arrow] (n.south)--(na.north);
\draw[support] (tc.north)--node[left,font=\sffamily\scriptsize,align=center]{\strut Sound\\\strut Support} (ta.south);
\draw[support] (nc.north)--node[right,font=\sffamily\scriptsize,align=center]{\strut Sound\\\strut Support} (na.south);
\draw[arrow] (ta.east)--(na.west) node[compare,pos=0.5] {\textbf{Property Change}\\may be unknown or non-scalar};
\draw[arrow] (tc.east)--(nc.west) node[compare,pos=0.5] {\textbf{Guarantee Change}\\compare logical strength and scope};
\draw[arrow] (to.east)--(no.west) node[compare,pos=0.5] {\textbf{Observed Difference}\\conditional on sampled tests};
\node[note] at (0,-3.16) {\textbf{Interpretation:} A weaker certificate is not a proof of physical degradation.\\A valid counterexample disproves the corresponding universal claim.};
\end{tikzpicture}%
}
\caption{Three distinct layers in assessing property degradation after controller replacement. A matched specification is required before comparing the teacher and neural systems. Certified statements provide property-specific guarantees under their hypotheses, whereas observations concern sampled trajectories or uncertainty realizations.}\label{fig:degradation_layers}
\end{figure*}
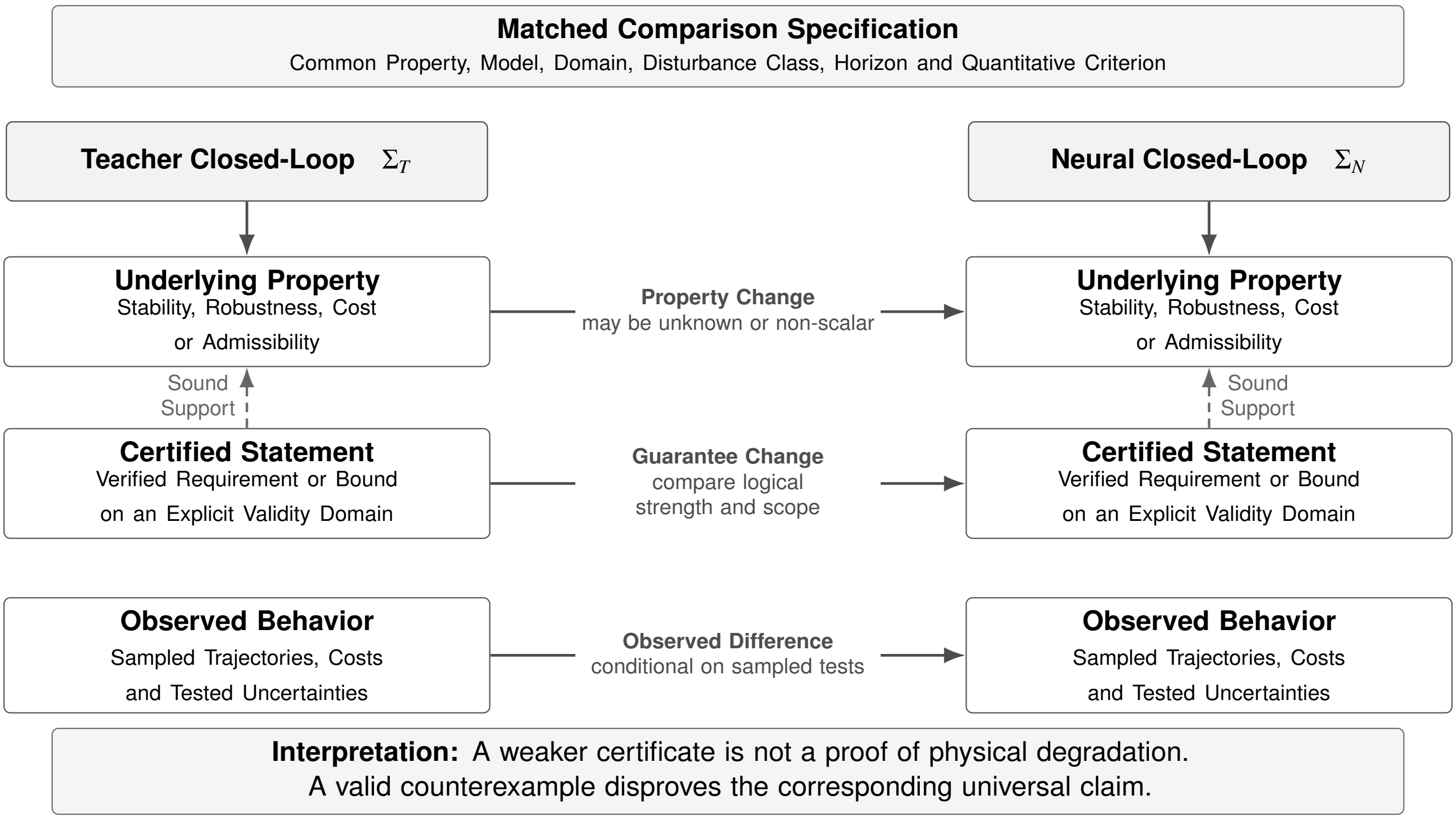

Figure~\ref{fig:degradation_layers} organizes these comparisons. Their interpretation requires a common plant and uncertainty model, compatible operating domains and horizons, and the same property definition. Where the guarantees are not reducible to a common numerical measure, the implication-based ordering in Eq.~\eqref{eq:inheritance_preorder} is more appropriate than an artificial degradation percentage. The distinction between an actual property, its certified bounds and the available observations also determines which conclusions can legitimately be drawn from a neural replacement.

\subsection{Robustness and Stability Degradation}\label{subsec:degradation_robustness}

A robustness margin is meaningful only relative to a specified feedback interconnection and perturbation family. For example, uncertainty in plant parameters, simultaneous gain and phase variations, and disturbance-to-output amplification describe different robustness questions; their margins cannot be compared simply because they concern the same controller. The dependence of nonlinear feedback robustness and disk margins on their uncertainty descriptions is well established \cite{seiler-2020,glad-1987}. For a shared convention in which larger radii represent greater perturbation tolerance, let $\alpha_T$ and $\alpha_N$ denote comparable robustness margins for the teacher and neural closed-loops. Their difference and normalized ratio are
\begin{equation}\label{eq:deg_robustness_indices}
\Delta_\alpha=\alpha_N-\alpha_T,\qquad
\eta_\alpha=\frac{\alpha_N}{\alpha_T},\quad \alpha_T>0.
\end{equation}
These indices quantify a property change only when the quantities have the same meaning and evidential status. If both are certified lower bounds, their ratio compares certificates, not necessarily the systems supremal margins. If they are obtained from frozen local realizations, the comparison applies to those realizations rather than automatically to the nonlinear feedback laws. Accordingly, the local-affine ratios $0.536$ (BL) and $0.962$ (ESS) reported in Section~\ref{subsec:certification_pid} describe the computed margins relative to the PID under a common perturbation convention. 

Teacher-relative trajectory bounds provide another means of characterizing the consequences of replacement, but they answer a different question from an absolute robustness margin. The keep-close analysis in \cite{zenati-2026} assesses deviations between an uncertain neural-controlled system and a teacher model, relating those deviations to robustness and safety requirements. By contrast, the robust-MPC approximation framework in \cite{alsmeier-2026} incorporates bounded neural approximation error as an input disturbance into the teacher design to establish safety and stability conditions. The latter is a constructive, teacher-aware design route rather than a post-training measurement of inherited margins. Neither approach justifies transferring an arbitrary teacher guarantee without checking the assumptions and uncertainty channels of the particular result.

Stability is less naturally summarized by a scalar. Local asymptotic convergence, practical stability around a residual set and convergence over different operating regions impose different requirements. Even if two Lyapunov inequalities yield numerical decay factors, their associated domains, equilibria, norms and disturbance assumptions may prevent a logical ordering. In the same way, the spectral radius of a frozen local-affine closed-loop model describes local asymptotic behavior, but does not determine the region of attraction or nonlinear transient performance. The relevant comparison is therefore between complete stability statements, including their validity domains. Stronger decay on a smaller certified region need not dominate weaker decay over a larger region, and a certificate restricted to one activation region does not establish stability across unverified transitions.

\subsection{Performance and Constraint Satisfaction}\label{subsec:degradation_performance}

Performance differences can be evaluated directly when the two systems are assessed using the same objective, initial condition, disturbance sequence and horizon. With the finite-horizon functional in Eq.~\eqref{eq:pres_cost_functional}, define
\begin{equation}\label{eq:deg_cost_difference}
\Delta_J^H(x_0,\mathbf w)
=J_N^H(x_0,\mathbf w)-J_T^H(x_0,\mathbf w).
\end{equation}
For a minimization objective, the sign of $\Delta_J^H$ identifies which controller has lower cost for that particular realization. A statement over an admissible comparison class $\mathcal S$ is stronger when supported by a verified upper bound
\begin{equation*}
\sup_{(x_0,\mathbf w)\in\mathcal S}
\Delta_J^H(x_0,\mathbf w)\leq\overline\Delta_J.
\end{equation*}
Such a bound presumes that both closed-loops are well defined on $\mathcal S$ and that the objective is evaluated consistently. If feasibility is part of the performance specification, an inadmissible trajectory cannot be declared better solely because it has a lower unconstrained cost. The estimate in Eq.~\eqref{eq:pres_finite_horizon_cost_bound} supplies one sufficient link from certified action error to cost difference, but its contractivity and regularity assumptions are essential.

The optimization structure of MPC offers alternatives to uniform action-error minimization. Maxout approximations admit explicit approximation-error assessments \cite{teichrib-2023}, whereas cost-guided learning uses MPC objective sensitivity to relate policy approximation to its performance consequences \cite{zhou-2024}. Training neural feedback policies directly against closed-loop objectives under parametric uncertainty addresses the same disconnect from another direction \cite{turan-2023}. These approaches are not interchangeable. A bound on the policy mapping is an intermediate result unless its effect on trajectories and objective values is controlled; closed-loop optimization, in turn, does not automatically certify a worst-case cost gap.

Evidence from closed-loop testing must also be qualified by its sampling assumptions. Probabilistic validation of neural approximations to robust nonlinear MPC provides confidence statements for specified finite-time performance indicators \cite{karg-2021}; it does not amount to deterministic verification over every initial state and disturbance. Similarly, nominal responses in Section~\ref{sec:Certification} can illustrate differences between a teacher and a trained neural policy, but without an explicitly matched cost and evaluation class they do not establish a general performance ranking. Approximation-induced changes in the asymptotic operating point constitute a further performance loss that cannot be inferred from transient cost alone.

Constraint preservation requires a different interpretation because admissibility must hold over a specified class of trajectories. Let $g(x,u)$ and $h(x_H)$ denote the largest normalized residuals of the stage and terminal constraints, respectively, with nonpositive values indicating constraint satisfaction. The finite-horizon worst-case violation is defined as
{\small
\begin{equation}\label{eq:deg_constraint_violation}
\nu_N^H(\mathcal S)=
\sup_{(x_0,\mathbf w)\in\mathcal S}
\max\left\{0,\max_{0\leq k<H}g(x_k^N,u_k^N),h(x_H^N)\right\}.
\end{equation}
}
The terminal term is omitted when no separate terminal constraint is specified. A verified equality $\nu_N^H(\mathcal S)=0$ establishes constraint satisfaction over the specified class of trajectories and time horizon. A single admissible test realization with a strictly positive violation disproves that universal claim; failure to observe a violation does not prove it. Infinite-horizon safety and recursive feasibility require additional invariance arguments. Moreover, numerical magnitudes are comparable across different constraints only after appropriate scaling or separate reporting in physical units.

The input-bound counterexample in Section~\ref{subsec:certification_mpc} illustrates the distinction between a locally certified invariant region and admissibility elsewhere, without requiring a second account of the experiment. More generally, a teacher control action on the boundary of the admissible input set has no outward error margin. An arbitrarily small action discrepancy can then violate the constraint, even when the learned and teacher trajectories remain close. This is precisely why the set tightening in Eq.~\eqref{eq:pres_safety_erosion} uses geometric information in addition to approximation error. Error-aware robust MPC can provide guarantees under such bounded discrepancies. In particular, ensemble approximations have been used to reduce the conservatism of Lipschitz-based error estimates entering robust nonlinear MPC guarantees \cite{tong-2025}. Feasibility-oriented learning through robust optimization \cite{domahidi-2011} and projection of network outputs onto admissible control polytopes \cite{chen-2018} offer different mechanisms for addressing constraints. In the latter case, the feasibility guarantee concerns the projected action, not the unconstrained network output.

\subsection{Certified Bounds Versus Observed Behavior}\label{subsec:degradation_certified_observed}

For nonlinear neural feedback, exact robustness margins, maximal stability regions and worst-case losses are often unavailable. Sufficient verification conditions therefore establish one-sided bounds or admissible subsets rather than exact values. Their usefulness depends on soundness, the scope of the modeled uncertainty and the numerical reliability of the computation. 

To make the distinction explicit, let $\alpha_j^\star$ be the supremal robust-stability radius of controller $j\in\{T,N\}$ for a fixed uncertainty convention, and let $\underline\alpha_j^{\mathrm{cert}}$ be a sound lower bound for the same system and convention. Then
\begin{equation}\label{eq:deg_margin_certificate_relation}
\underline\alpha_j^{\mathrm{cert}}\leq\alpha_j^\star,
\qquad j\in\{T,N\}.
\end{equation}
Even if $\underline\alpha_N^{\mathrm{cert}}<\underline\alpha_T^{\mathrm{cert}}$, the ordering of $\alpha_N^\star$ and $\alpha_T^\star$ remains undetermined unless additional bounds resolve the gap. Similarly, inclusion between two certified Lyapunov sublevel sets is a comparison of established regions, not necessarily of the true regions of attraction. Differences in storage-function classes, relaxations or regional partitions can change the established bounds without any change to the controllers.

The constraint-violation measure in Eq.~\eqref{eq:deg_constraint_violation} allows a complementary two-sided interpretation. Let $\underline\nu_N^{\mathrm{obs}}$ be the largest violation found among admissible, correctly evaluated tests, and let $\overline\nu_N^{\mathrm{cert}}$ be a sound upper bound over the full class $\mathcal S$. Necessarily,
\begin{equation}\label{eq:deg_violation_sandwich}
0\leq\underline\nu_N^{\mathrm{obs}}
\leq\nu_N^H(\mathcal S)
\leq\overline\nu_N^{\mathrm{cert}}.
\end{equation}
A positive observed lower bound gives a counterexample, whereas an upper bound equal to zero establishes admissibility for the specified class. If the observed lower bound is zero while the certified upper bound is positive, admissibility remains unresolved. The interval describes what remains unresolved by the available analysis and tests, not the magnitude of physical degradation caused by neural replacement.

Reachability analysis provides a concrete example of this evidential distinction. Combining Taylor models with zonotopes can improve the treatment of dependencies during closed-loop reachable-set propagation \cite{schilling-2022}. The RINO method computes both outer and inner approximations, with different verification and falsification roles \cite{goubault-2022}. Simulation-guided reachable-set estimation similarly uses sample trajectories to direct a broader enclosure computation \cite{xiang-2020}. A sound outer approximation that excludes unsafe states supports safety, whereas a validated reachable witness of an unsafe state disproves it. An oversized outer enclosure that intersects the unsafe set, by itself, establishes neither outcome. The resulting verification gap reflects enclosure quality as well as the system dynamics.

Other sources of conservatism arise from restricted Lyapunov functions, IQC multipliers and activation-region representations. Increasing the expressiveness of a certificate may reduce conservatism but increase computational effort; mixed-integer verification also introduces scalability and numerical-tolerance considerations. These limitations must be separated from uncertainty about the plant and from finite-sample statistical error. In the inheritance profile of Eq.~\eqref{eq:inheritance_profile}, the guarantee $\mathcal G_N$ should consequently be read together with the evidence $\mathcal E_{\mathcal P}$, including the certificate domain, assumptions and computational status.

Table~\ref{tab:degradation_metrics} summarizes which quantitative comparisons are meaningful for each property, the compatibility conditions they require and the conclusions that their evidence can support. It complements the case-specific profile in Table~\ref{tab:certification_profiles} by focusing on interpretation rather than on the provenance of individual guarantees.

\begin{table*}[t]
\centering
\caption{Interpreting quantitative degradation in neural network controller replacement. Comparisons require compatible property definitions, validity domains and evidential status.}\label{tab:degradation_metrics}
\small
\setlength{\tabcolsep}{4pt}
\renewcommand{\arraystretch}{1.14}
\begin{tabular}{@{}>{\raggedright\arraybackslash}p{0.12\textwidth}>{\raggedright\arraybackslash}p{0.27\textwidth}>{\raggedright\arraybackslash}p{0.28\textwidth}>{\raggedright\arraybackslash}p{0.25\textwidth}@{}}
\toprule
Property & Quantitative comparison & Required compatibility & Interpretation limit \\
\midrule
Robustness & Margin difference or ratio; certified induced-gain level & Uncertainty family, interconnection, plant and validity region & Weaker certified margin need not imply weaker actual robustness \\
Stability & Decay requirement; equilibrium deviation; invariant-set inclusion & Equilibrium or target set, region, norm and disturbances & Different Lyapunov normalizations or regions may preclude comparison \\
Performance & Closed-loop cost difference $\Delta_J^H$; confidence-qualified loss & Objective, horizon, initial states, disturbances and feasibility & Sampled improvement does not establish worst-case improvement \\
Constraints & Maximum violation $\nu_N^H$; admissible-set inclusion & Constraints, scaling, horizon and uncertainty class & No sampled violation is not a universal safety certificate \\
\bottomrule
\end{tabular}
\end{table*}

\subsection{Critical Synthesis and Open Challenges}\label{subsec:degradation_challenges}

The preceding comparisons place two requirements on future certification methods. They must establish properties for the implemented interconnection, and they must report bounds whose domains and uncertainty assumptions allow a meaningful comparison with the teacher. Improving either element without the other can leave the assessment of replacement unresolved. Three research directions follow from this observation.

The first concerns the allocation of approximation accuracy and verification effort across the operating domain. Uniform policy-error bounds can be wasteful where teacher stability or constraint margins are large and insufficiently informative near active constraints or transitions between affine regions. Recent results on ReLU representations of MPC explicitly connect network complexity, state-dependent approximation and guaranteed performance, using projection to enforce hard constraints \cite{li-2026}. MPC policy sensitivities have also been exploited for efficient training-data augmentation \cite{krishnamoorthy-2021}; this can improve representation of the target mapping without independently certifying the learned feedback. These results motivate regional analysis that combines local sensitivity, admissible-set geometry and certificate conditions while controlling transitions between regions and uncertainty realizations. A smaller network or a larger verified set is not, by itself, evidence of a stronger guarantee unless the full specification is retained.

The second concerns the discrepancy between the analyzed policy and its deployed realization. Learned feedback may visit states poorly represented in the training distribution; the consequences of such shifts are particularly significant for continuous-action imitation \cite{simchowitz-2025}. Closed-loop data-generation methods can address exposure during learning, but the effect of unmodeled dynamics, numerical approximation, sensing and actuator limits must still be included in the guarantee claimed for deployment. A certificate valid for the nominal mathematical model need not cover these implementation effects. Their explicit treatment is essential to distinguish an actual failure of the neural network controller from a change in the system being evaluated.

The third concerns recovery after an initial verification attempt. A localized counterexample, equilibrium offset or restrictive certificate class calls for a more targeted response than increasing network capacity indiscriminately. Runtime monitoring has been used to generate counterexample-informed training data and jointly repair neural policies and their candidate certificates, with empirical evidence in black-box settings \cite{yu-2025}. Adaptive correction of approximate economic MPC provides another route for addressing asymptotic performance loss \cite{krishnamoorthy-2021b}. These interventions must be assessed for the resulting closed-loop system, and their costs, domains and remaining assurance gaps should be reported alongside any recovered property.

A useful reporting protocol would therefore specify the property and teacher requirement, the plant and uncertainty class, the comparison domain and horizon, the certificate structure, and the distinction between validated computation, statistical confidence and empirical observations. It would also identify whether the guarantee concerns the raw neural policy or an implementation modified by correction or supervision. These details allow the property-specific inheritance profile to serve as a common basis for critical comparison without collapsing distinct guarantees into a single score. Quantifying degradation then becomes an assessment of the demonstrable change in a closed-loop property, the strength of the available evidence and the additional conditions required for a stronger claim.

\section{Concluding Remarks}\label{sec:conclusions}
Replacing established feedback controllers with neural network policies raises a fundamental question concerning the preservation of closed-loop properties beyond the accuracy of the learned control law. This review has addressed this problem through a general property-inheritance framework that characterizes the origin, mechanism, guarantee, assurance stage and supporting evidence of control-theoretic guarantees. The framework is not restricted to a particular controller architecture, learning methodology or teacher policy, providing a common basis for examining neural network controller replacement across different control settings. In this context, counterexamples are particularly illustrative, as they expose the limitations of approximation-based reasoning and demonstrate why the preservation of individual closed-loop properties requires property-specific justification.

The reviewed literature and illustrative examples demonstrate that nominal agreement with a teacher controller does not necessarily imply the preservation of stability, robustness, performance or constraint satisfaction. Conversely, the inability to establish an inherited guarantee does not establish degradation of the underlying closed-loop property. Distinguishing teacher-based inheritance, independent certification and selective property recovery is therefore essential, as is separating actual property degradation from certification conservatism and empirically observed behavior. Future research should focus on extending guarantees to broader operating regions, reducing certification conservatism and developing systematic methods for preserving or recovering closed-loop properties. A further research direction concerns the development of an algebraic structure for property inheritance, enabling the combination of guarantees established through different mechanisms and the composition of transfer relations across successive controller replacements. Ultimately, reliable neural network controller replacement requires moving beyond approximation accuracy toward explicit, verifiable and appropriately scoped guarantees for the resulting closed-loop system.

\section*{Declaration of Interest Statement} The authors declare that they have no known competing financial interests or personal relationships that could have appeared to influence the work reported in this paper.

\section*{Acknowledgements} This work has received support from the Spanish Government under MICINN projects PID2024-156522OB-C33 and SMART-LEM PCI2023-145977-2 co-funded by European Union.


\bibliographystyle{elsarticle-num}
\bibliography{references}

\end{document}